\RequirePackage{fix-cm}
\documentclass[aps,prl,reprint,superscriptaddress,longbibliography]{revtex4-2}
\usepackage{amsmath,amssymb,amsthm}
\usepackage{graphicx,booktabs,array,tikz}
\usetikzlibrary{decorations.pathreplacing}
\usepackage[colorlinks=true]{hyperref}
\definecolor{manuscriptlink}{rgb}{0.04,0.27,0.34}
\hypersetup{bookmarksnumbered=true,bookmarksdepth=2,linkcolor=manuscriptlink,
  citecolor=manuscriptlink,urlcolor=manuscriptlink,
  pdftitle={Optimal compression for remote qubit gates},pdfauthor={Yuxiang Yang, Jinzhao Wang}}
\newtheorem{theo}{Theorem}
\newtheorem{lemma}{Lemma}
\newtheorem{proposition}{Proposition}
\newtheorem{cor}{Corollary}

\newcommand{\prooflater}[1]{\par\noindent{\small\itshape Proof in Sec.~\ref{#1}.}\par}
\providecommand{\bra}[1]{\langle #1\rvert}
\providecommand{\ket}[1]{\lvert #1\rangle}

 \def\map#1{\mathcal #1}
\def\<{\langle}\def\>{\rangle}

\def\Tr{\operatorname{Tr}}\def\:{\hbox{\bf
    :}}
\def\diag{\operatorname{diag}}

\def\grp#1{\mathsf{#1}}

\def\spc#1{\mathcal{#1}}
\def\rank{\mathsf{rank}}

\providecommand{\Tr}{\operatorname{Tr}}
 
\newcommand{\Sym}{\operatorname{Sym}}
\newcommand{\Ad}{\operatorname{Ad}}
\newcommand{\Id}{\mathbb I}

\newcommand{\carr}{\mathsf{carr}}

\begin{document}
\title{Optimal compression for remote qubit gates}
\author{Yuxiang Yang}
\affiliation{QICI Quantum Information and Computation Initiative, School of Computing and Data Science, The University of Hong Kong, Pokfulam Road, Hong Kong SAR, China}
\author{Jinzhao Wang}
\affiliation{Zyphra, San Francisco, CA 94105, USA}
\begin{abstract}
In quantum sensing or computing, it is a fundamental task for Alice, who holds an unknown input, to request the action of a quantum device from a remote party, Bob, with the goal of minimizing the total communication cost. 
We consider the task of remote qubit gate compression, where Alice's request is $n$ parallel queries of the device, which implements the same unknown qubit gate $U$ in each query, and Bob makes exactly $n$ black-box queries to $U$. We show that the optimal leading-order cost is $3\log_2 n$ qubits when the laboratories can communicate in between queries and $(7/2)\log_2 n$ otherwise.
\end{abstract}
\maketitle

\begin{figure*}[t]
  \centering
  \includegraphics[width=0.9\textwidth]{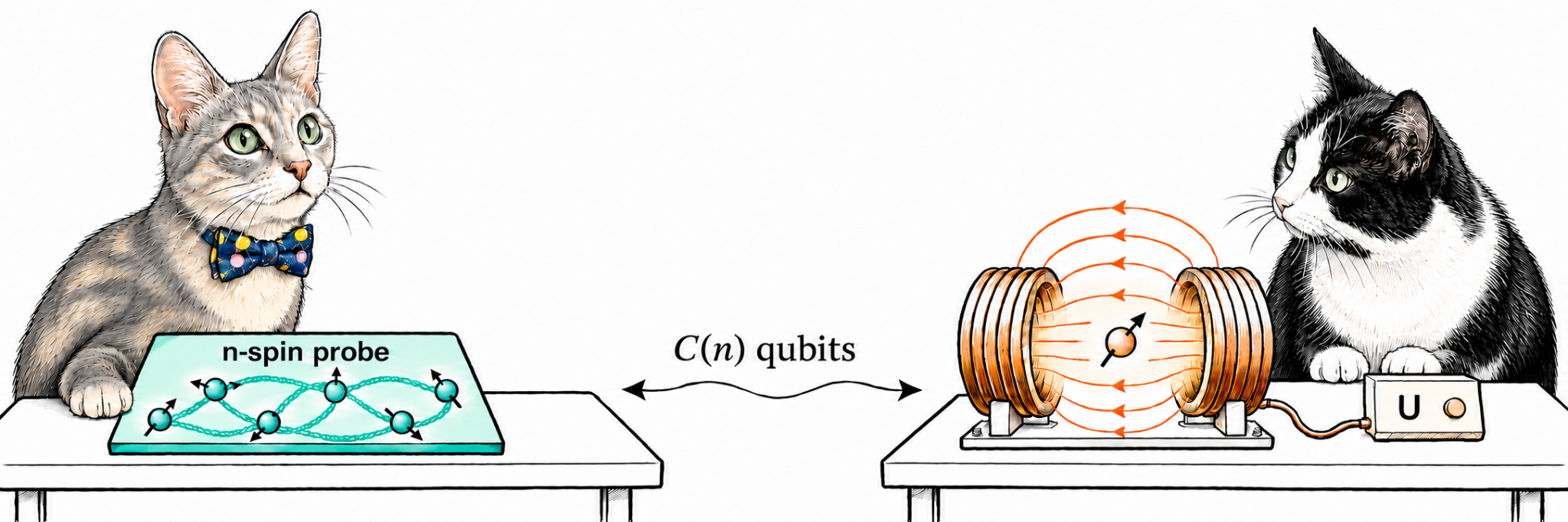}
  \caption{\textbf{Remote quantum magnetometry.} Alice (left) prepares an
    entangled $n$-spin probe. At Bob's laboratory (right), a magnetic
    field induces an unknown single-spin rotation $U$. Using exactly
    $n$ queries to $U$, Alice and Bob implement $U^{\otimes n}$ on Alice's probe up to a vanishing error. The main objective is to minimize the
    total communication cost $C(n)$.}
  \label{fig:remote-magnetometry}
\end{figure*}

\noindent{\it Introduction.}
Estimating an unknown rotation $U=\exp(-i\vec{n}\cdot\vec{\sigma})$
with an entangled probe is a fundamental task in quantum sensing.
In the remote setting illustrated in Fig.~\ref{fig:remote-magnetometry},
one station prepares an entangled state of $n$ qubits, while a distant
sensor has access to $n$ queries of $U$. 
The action that the station needs from the sensor is $U^{\otimes n}$ on the state.  
Vector magnetometry uses such collective gates to encode the components of a field~\cite{baumgratz2016field}, and remote vector-field sensing has been demonstrated in a superconducting network~\cite{zhang2026network}. 
Another scenario is cloud quantum computing, where a client remotely accesses a quantum processor implementing a proprietary or physically specialized quantum program $U$ through a quantum application programming interfaces~\cite{garcia2022quantum,nguyen2024qfaas}. By batching multiple calls to the same program, the client delegates the collective gate $U^{\otimes n}$, while its quantum data may remain entangled with its local memory. 
Experiments have demonstrated coherent gates between optically linked processors~\cite{main2025distributed}. For a gate available only through queries to the device, the communication question is how much quantum information must cross the link. 
The same scenario emerges when comparing devices in separate laboratories~\cite{zheng2024comparison}. If one device supplies $U$ and the other supplies $V$, bringing the action of $U^{\otimes n}$ to the second laboratory allows it to perform a joint test of the two devices~\cite{hashimoto2022comparison}.

In all these settings, communication can be the bottleneck.
We call the task of applying $U^{\otimes n}$ to an arbitrary remote input using exactly $n$ queries \emph{remote gate compression} and seek its minimum communication cost to the leading order of $n$.
The compression of $n$-copy quantum states (i.e., $\rho^{\otimes n}$ where $\rho$ is a partially or completely unknown state) has been studied in various works~\cite{plesch2010efficient,blumekohout2013gathering,rozema2014quantum,yang2016prlefficient,yang2016prlyang,yang2018prsaquantum,yang2018clocks,yang2018titcompression,yang2025shallow,hayden2026freeentropy,hayden2026density}. For qubit states, the minimal cost is $(3/2)\log_2 n$ (qu)bits in the leading order~\cite{yang2016prlyang}, suggesting a cost of $3\log_2 n$ when applied to a round trip. However, gate compression is fundamentally more complex, and how this rate is related to the ultimate limit is highly uncertain, as the unknown input state can be highly entangled and far from product states.

In this work, we pinpoint $3\log_2 n$ as the ultimate rate of $n$-query qubit gate compression. This rate, which we shall term \emph{the Holevo limit}, matches the Holevo $\chi$ quantity~\cite{holevo1973} of the $n$-query gate ensemble, which upper bounds the amount of classical information extractable from it.
The Holevo limit draws a tight connection between this compression task and quantum metrology, as resolving the three parameters of a qubit gate to order $1/n$, widely known as the Heisenberg limit of quantum metrology~\cite{giovannetti2006,chiribella2004efficient}, requires a grid of order $n^3$ gates~\cite{processcost}.
Interestingly, we also show that the timing of communication determines the attainability of the Holevo limit. If the parties are not allowed to exchange messages between queries, for instance, if all queries must be simultaneous, the minimum cost increases to $(7/2)\log_2 n$ in the leading order, even with arbitrary local processing.

Fundamentally, our work sheds light on the boundary between classical and quantum information. 
The optimal rate coincides, to leading order, with the Holevo bound on
the classical information obtainable from $n$ queries to $U$.
Following the intuition that ``quantum information becomes classical in the regime of many copies'' emerged in the study of quantum cloning, programming, and learning~\cite{bae2006cloning,chiribella2006classical,chiribella2016superreplication,bisio2010learning,yang2020programming},
this coincidence suggests that
any protocol attaining the optimal rate might have to extract classical
information about $U$ by measurement. By contrast, our protocol attains this rate
coherently, without any measurements at either laboratory. Moreover, as
we show in the End Matter, classical communication alone incurs a
nonvanishing error even if Alice and Bob can exchange arbitrarily many
bits.
Our results, therefore, establish quantum gate compression as a prototype where genuine quantumness is superior even in the many-copy regime.

\smallskip

\noindent{\it The setup.}  
Alice and Bob start in a product state.
Alice's $n$-qubit input and an inaccessible reference register $X$ are in an arbitrary joint state $\psi$. Bob has oracle access to an unknown qubit gate $U\in\grp{SU}(2)$, whose channel is $\map{U}(\cdot)=U(\cdot)U^\dag$.  The objective is to implement $U^{\otimes n}$ on Alice's input with the minimum total communication, measured by the total number $C(n)$ of (qu)bits exchanged between Alice and Bob. Bob must make exactly $n$ queries to $U$, and the output must approximate $(\map{I}_X\otimes\map{U}^{\otimes n})(\psi)$ with error vanishing in $n$. Writing $\mathcal P_U$ for the channel implemented by the protocol, we require that the diamond norm error
\begin{align}\label{eq:main-error}
    \eta_n=\frac12\sup_{U\in\grp{SU}(2)}\|\map{U}^{\otimes n}-\mathcal P_U\|_{\diamond}
\end{align}
vanishes as $n\to\infty$.

\smallskip

\noindent\textit{The Schur-Weyl limit.} 
Sending all $n$ qubits to Bob and back gives $C(n)\le 2n$. The Schur-Weyl decomposition gives a logarithmic upper bound.
In the Schur-Weyl basis~\cite{local-schur}, the collective gate takes the form 
\begin{equation}\label{eq:letter-schur}
 U^{\otimes n}\simeq\bigoplus_{j=0}^{N}D_j(U)\otimes I_{\mathcal M_j},
 \quad d_j:=\dim\mathcal R_j=2j+1 .
\end{equation}
Here, the irreducible representation (irrep) register $\mathcal R_j$ carries the spin-$j$ representation $D_j(U)$ of the gate, and the multiplicity register $\mathcal M_j$ indexes the copies of that representation.
We focus on even $n=2N$. The total spins are then the integers $0,1,\ldots, N$. For odd $n$, we apply the even protocol to $n-1$ qubits and send the last qubit to Bob and back. This uses one query and two additional transmitted qubits. The leading order of the cost is unaffected.

Based on Eq.~\eqref{eq:letter-schur}, Alice can keep $\mathcal M_j$, sending $\mathcal R_j$ and the index $j$, and Bob sends them back after implementing $U^{\otimes n}$. This leads to a zero-error protocol achieving a cost $4\log_2 n$ (in the leading order)~\cite{superrep}, which we term \emph{the Schur-Weyl limit}.

\smallskip

\noindent\textit{The Holevo limit.} As for the lower bound on the total communication cost, it can be shown for Haar-distributed $U$, up to an additive correction vanishing with $\eta_n$~\cite{processcost} (Sec.~\ref{d:converse}), that $C(n)$ is lower bounded by the Holevo information~\cite{holevo1973} of the ensemble $\{(\map{I}_X\otimes\map{U}^{\otimes n})(\psi)\}$, maximized over all inputs $\psi$. We refer to this optimized information bound as the Holevo limit.
More generally, for the compression of $n$-copy quantum resources, the Holevo limit matches
\begin{align}\label{eq:holevo}
    f\log_2(1/\epsilon_n)
\end{align}
in the leading order, where $f$ is the number of unknown parameters and $\epsilon_n$ denotes the optimal estimation precision — for example, the smallest root-mean-square error obtainable from the $n$-copy resource. 
Intuitively, by a packing argument of the parameter space, specifying $f$ parameters at resolution $\epsilon_n$ requires $\log_2[(1/\epsilon_n)^f]$ bits of information.

For $d$-dimensional quantum states, $\epsilon_n$ scales as $1/\sqrt{n}$ by the standard quantum limit~\cite{giovannetti2006}, and Refs.~\cite{yang2016prlyang,yang2018titcompression} have established the attainability of the Holevo limit $[(d^2-1)/2]\log_2 n$.
For qubit gates, the Holevo limit becomes $3\log_2 n$, since $\epsilon_n$ scales as $1/n$ (widely known as the Heisenberg limit of quantum metrology~\cite{giovannetti2006,hayashi2006su2}), which shows a gap of $\log_2 n$ from the Schur-Weyl limit.

The main result of this work is to close the gap and prove that qubit gates can be optimally compressed at the Holevo limit:
 \begin{theo}[Optimal compression of $U^{\otimes n}$]\label{thm:result}
There exists a protocol with exactly $n$ queries and
\begin{align}
 C(n)&\le 3\log_2 n+O(\log_2\log_2 n),\label{eq:cost}\\
 \eta_n&=O\big([\ln(n+2)]^{-3}\big).\label{eq:error}
\end{align}
It uses $O(\log_2 n)$ query blocks and $O(\log_2 n)$ one-way messages.
\end{theo}

\smallskip

\begin{figure*}[t]
\centering
\begingroup
\definecolor{alicebg}{HTML}{E7F2FA}
\definecolor{aliceink}{HTML}{245B7A}
\definecolor{bobbg}{HTML}{FBEDDB}
\definecolor{bobink}{HTML}{805126}
\definecolor{wireink}{HTML}{293B47}
\resizebox{\textwidth}{!}{%
\begin{tikzpicture}[x=1cm,y=1cm,font=\sffamily\small,text=wireink,
  wire/.style={draw=wireink,line width=.65pt},
  message/.style={wire,->,>=stealth,line width=1pt},
  gate/.style={draw,fill=white,rounded corners=1.5pt,line width=.7pt,
      minimum height=.65cm,inner xsep=4pt,inner ysep=2pt,align=center},
  ag/.style={gate,draw=aliceink},bg/.style={gate,draw=bobink},
  owner/.style={anchor=west,font=\sffamily\bfseries,inner sep=0pt},
  label/.style={font=\sffamily\footnotesize,inner sep=1.5pt}]
\fill[alicebg] (0,1.35) rectangle (19.18,2.80);
\fill[bobbg] (0,-.10) rectangle (19.18,1.35);
\node[owner,text=aliceink] at (.17,2.08) {Alice};
\node[owner,text=bobink] at (.17,.62) {Bob};

\draw[wire] (1.08,2.08)--(18.80,2.08);
\draw[wire] (3.02,.62)--(16.75,.62);
\node[ag] at (2.03,2.08) {Schur\\encode};
\node[label,above] at (5.61,2.10) {retain $j,\alpha$};
\node[bg] at (4.04,.62) {Unpack\\$I_{r(j)}$};
\node[bg] at (5.86,.62) {Coarse block\\$U^{\otimes 2N_*}$};

\draw[rounded corners=2pt,dashed,draw=wireink,line width=.65pt]
  (7.05,.03) rectangle (13.89,2.67);
\node[anchor=south,font=\sffamily\small,inner sep=2pt] at (10.47,2.80)
  {Repeat for $i=0,\ldots,d_{\rm tot}-1$};
\node[ag] at (8.07,2.08) {Encode $z_i$};
\node[bg] at (10.47,.62) {Load $j_i(z_i)$\\$U^{\otimes 2N_i}$};
\node[ag] at (12.77,2.08) {Uncompute};
\node[bg] at (15.31,.62) {Repack $\carr$\\Bell-encode $r(j)$};
\node[ag] at (17.94,2.08) {Erase $r(j)$\\decode};

\foreach \x in {3.02,9.12}{
  \fill[wireink] (\x,2.08) circle (1.5pt);
  \draw[message] (\x,2.08)--(\x,.65);}
\foreach \x in {11.55,16.75}{
  \fill[wireink] (\x,.62) circle (1.5pt);
  \draw[message] (\x,.62)--(\x,2.05);}
\node[label,anchor=west] at (3.08,1.55) {$\carr,r(j),e_B$};
\node[label,anchor=west] at (9.18,1.55) {$e_A$};
\node[label,anchor=east] at (11.49,1.55) {$e_A$};
\node[label,anchor=west] at (16.81,1.46) {$\carr$, erasure qubits};
\end{tikzpicture}%
}
\endgroup
\caption{\textbf{The base protocol of optimal compression.} Vertical arrows carry coherent messages. Alice sends the carrier register $\carr$, the rank of the reference spin $r(j)$, and Bob's half $e_B$ of a Bell pair. Her half $e_A$ makes one coherent round trip per digit. Bob loads the spin specified by $r(j)$ and, in a fine slot, $z_i$, queries $U$ on every wire in the block and unloads.}
\label{c:fig}
\end{figure*}
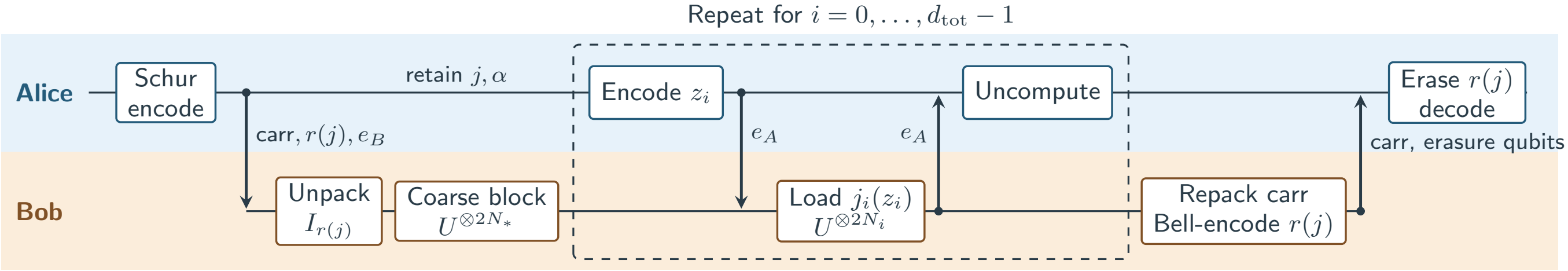

\noindent{\it The coherent round trip.} 
For warm-up, consider the $n$-query compression of $\grp{U}(1)$, i.e., the group of phase gates $U_\theta=\diag(1,e^{i\theta})$ with an unknown $\theta\in[0,2\pi)$. Switching to the Fock basis, the task is for Bob to apply the induced gate $\sum_{j=0}^{n}e^{ij\theta}|j\>\<j|$ to Alice's state. The Schur-Weyl limit, achieved by sending the $(n+1)$-dimensional weight register to Bob and back, costs $2\lceil\log_2(n+1)\rceil$ qubits~\cite{dur2015superreplication}, while the Holevo limit equals $\log_2 n$. 

The gap can be filled by a \emph{coherent round trip}, realized through the reversible cobit communication~\cite{harrow}  (see Lemma~\ref{lem:round} in the End Matter). Given a Bell pair, Alice and Bob can realize a gate $V_z$ on Bob's data controlled by Alice's two-qubit digit register $|z\>$, using one transmitted qubit in each direction and restoring the pair. To implement the phase $e^{ij\theta}$ block by block, write $j=\sum_l z_l4^l$ in base four.
Starting from a product state, Alice establishes the pair by sending one half to Bob.
Each coherent round trip implements one factor $e^{iz_l4^l\theta}$ at a cost of two transmitted qubits, while the Bell pair is only used catalytically.
Consequently, a zero-error $\grp{U}(1)$ protocol with the overall cost  $2\log_4 n=\log_2 n$ (up to a constant overhead) is obtained, achieving the Holevo limit.

The $\grp{U}(1)$ case sheds light on reducing the cost of $\grp{SU}(2)$ compression by sending the label $j$ of irreducible representations.
Nevertheless, there is a key distinction between $\grp{U}(1)$ and $\grp{SU}(2)$. The former is Abelian, and its irreducible representations are one-dimensional ($e^{ij\theta}$). This simplicity allows one to implement the gate digit-by-digit and the phase kickback trick multiplies the implementations together to $e^{ij\theta}$. For the latter, the challenge is to find digit-wise implementations that combine to a good approximation of $D_j(U)$.

\smallskip

\noindent\textit{Splitting the spin among query blocks.} Back to $\grp{SU}(2)$, 
suppose Bob knows how to write the spin as $j=j_*+\sum_i j_i$.  
A spin-$j$ state occupies the symmetric subspace of $2j$ qubits. 
Grouping those qubits into sets of sizes $2j_*,2j_0,\ldots$ gives an isometry $\Gamma_j:\spc{R}_j\to\spc{R}_{j_*}\otimes\bigotimes_{i}\spc{R}_{j_i}$ satisfying the intertwining relation
\begin{equation}\label{eq:letter-splitting}
 \Gamma_jD_j(U)=\left[D_{j_*}(U)\otimes\bigotimes_iD_{j_i}(U)\right]\Gamma_j .
\end{equation}
This identity holds for every input to the spin sector. It suggests a block-by-block protocol.
Bob can implement the gates $D_{j_*}(U),D_{j_0}(U),\dots$ at different times. He computes the coarse spin $j_*$ from Alice's initial message and each fine spin $j_i$ when the corresponding digit arrives by coherent round trip.
The difficulty is to put the data for each spin in the right register. Alice can perform the splitting $\Gamma_j$ using her retained $j$, but Bob must unpack the data before he receives the remaining digits of $j$.

\smallskip

\noindent\textit{Approximate spin splitting.}
Since $\Gamma_j$ is an isometry, the split state can fit in a carrier $\carr$ of dimension $n+1$. The difficulty is that Bob has to unpack the carrier without knowing the full spin label $j$. We circumvent this difficulty by choosing the splitting such that different values of a fine digit correspond to nearby spins.

Let $A=\lceil[\ln(n+2)]^{20}\rceil$. We divide the query wires into a coarse block and $d_{\rm tot}=\lfloor\log_4\max\{1,N/A^2\}\rfloor$ fine slots, with spin capacities $N_i=(A+3)4^i$ and $N_*=N-\sum_iN_i$. For each $j$, we leave the lowest $d=d(j)\le d_{\rm tot}$ base-four digits to be communicated later, writing
\[
 j=r(j)+\sum_{i=0}^{d-1}z_i4^i,\qquad r(j)=4^d\lfloor j/4^d\rfloor.
\]
The reference spin $r(j)$ is obtained by setting those $d$ digits to zero. In slot $i<d$, the spin is chosen as $j_i=(A+z_i)4^i$. The remaining spin is distributed among the coarse block and the inactive slots ($i\ge d$), so that $r(j)=j_*+\sum_i j_i(0)$. The depth $d$ is chosen to be as large as the spin and query budgets allow. As shown in Sec.~\ref{c:registers}, this choice leaves only a polylogarithmic number of possible values of $r(j)$, each of which determines $d$, $j_*$ and all~$j_i(0)$.

The advantage of introducing the baseline $A$ is that changing a fine digit changes the corresponding spin by at most a fraction $3/A$. For such nearby spins, one can construct embeddings $J_{i,2j_i}:\spc R_{j_i}\to\spc H_i$ into a common Hilbert space by relabeling the Dicke basis. The new basis labels record a band of excitation fractions and the displacement from its center. As a result, spin coherent states pointing in the same direction but belonging to different spins become close after the embeddings, up to a phase. The mean squared error over the coherent-state directions is $O(A^{-1/2})$ (Lemma~\ref{lem:dicke}). Each embedding can nevertheless be inverted exactly given $j_i$.

Including the coarse embedding $J_{*,2j_*}$, we obtain the ideal placement of the data,
\[
 W_j=\left(J_{*,2j_*}\otimes\bigotimes_i J_{i,2j_i}\right)\Gamma_j.
\]
Since $\Gamma_j$ maps a spin coherent state to a product of coherent states of smaller spins, the above estimate allows us to bound the leakage of $W_j(\spc R_j)$ outside the reference space. More precisely, choose an $(n+1)$-dimensional subspace $\spc S_{r(j)}$ containing $W_{r(j)}(\spc R_{r(j)})$, and let $I_{r(j)}:\spc H_{\carr}\to\spc S_{r(j)}$ be an isometry onto it. Denote by $F_j$ the isometric polar factor of $I_{r(j)}I_{r(j)}^\dagger W_j$, completed on its kernel. The map $F_j$ approximates the ideal placement $W_j$ but, unlike $W_j$, has its image entirely in $\spc S_{r(j)}$. Alice can thus encode the data by $I_{r(j)}^\dagger F_j$, and Bob can unpack them by $I_{r(j)}$ without knowing the fine digits.

\smallskip

\noindent\textit{The compression protocol.}
The base protocol is illustrated in Fig.~\ref{c:fig}. Alice performs the Schur transform and retains the spin label $j$ and the multiplicity register. She sends the carrier in the state $I_{r(j)}^\dagger F_j\ket\psi$, together with the rank of $r(j)$ in the list of reference spins and, if there are fine slots, one half of a Bell pair. Bob applies $I_{r(j)}$ to the carrier, obtaining $F_j\ket\psi$. At this point, all the data are at Bob's site, though the spins of the active fine slots are yet to be specified.

Knowing $j_*$ from $r(j)$, Bob first runs the coarse query block. For each fine slot $i$, Alice communicates $z_i$ by a coherent round trip. With this digit, Bob determines $j_i=j_i(0)+z_i4^i$ and loads the data onto $2j_i$ symmetric wires, preparing $N_i-j_i$ singlets on the remaining wires. He applies $U$ to all $2N_i$ wires and undoes the loading operation. As the singlet is invariant under $U\otimes U$, this implements $D_{j_i}(U)$ on the selected spin space. Bob then returns the control qubit, allowing Alice to restore the Bell pair. The same procedure is carried out for inactive slots with $z_i=0$. The number of queries is therefore independent of $j$ and equals $2N_*+\sum_i2N_i=n$.

On the ideal placement, Eq.~\eqref{eq:letter-splitting} guarantees that the above sequence of operations takes $W_j\ket\psi$ to $W_jD_j(U)\ket\psi$. After the last query block, Bob repacks the data into $\carr$ and returns it to Alice, along with the qubits needed to erase his copy of $r(j)$ (Lemma~\ref{lem:erase}). Alice then decodes the carrier and inverts the Schur transform. The decoding maps are extended isometrically to account for any leakage outside the respective encoding spaces.

It remains to make the error bound uniform over input states. For this purpose, we add a randomization layer to the base protocol. Alice distributes a seed $a$ from a finite list of rotations $\{g_a\}$. She applies $g_a^{\otimes n}$ to her input, Bob replaces each query by $g_aUg_a^{-1}$, and Alice undoes the rotation at the output. Averaging over the seed yields a vanishing diamond norm error at an additional communication cost of $O(\log_2\log_2 n)$ qubits, which is negligible compared with the leading order. See Appendices~\ref{app:C} and~\ref{app:D} for details.

\smallskip

\noindent\textit{Accuracy and cost.} 
Replacing the actual operation $F_j$ by $W_j$ would make the implementation of $D_j(U)$ perfect. Therefore, inserting $W_j$ between the actual input and output leaves two error terms, one from $F_j-W_j$ before the queries and one after them. For $t=\ln(n+2)$, their mean squared norms on the maximally mixed spin state obey
\[
 \frac{\operatorname{Tr}[(F_j-W_j)^\dagger(F_j-W_j)]}{2j+1}=O(t^{-9}).
\]
Sharing the random seed $a$ makes the bound uniform. A single list of $O(t^{13})$ gates bounds both averaged squared errors by $O(t^{-6})$ on every normalized input, uniformly in $U$, including superpositions of spins. The triangle inequality then gives $\eta_n=O(t^{-3})$ (Appendix~\ref{app:D}).

As for the cost $C(n)$, the carrier costs $2\lceil\log_2(n+1)\rceil$ qubits over both transmissions. The digit round trips cost $2d_{\rm tot}\le\log_2 n$ qubits in total. The index of $r(j)$, its erasure, the seed, and the initial Bell half together cost $O(\log_2\log_2 n)$, matching Eq.~\eqref{eq:cost} (Appendix~\ref{app:E}).

\smallskip

\noindent\textit{Computational efficiency.}
We provide a brief summary of the computational complexity of the protocol.
In the standard circuit model of one-qubit gates, CNOTs, clean ancillas and all-to-all connectivity within each laboratory, Alice and Bob use $O(n^3)$ and $O(n^2)$ local gates, respectively. The bottleneck is the Schur transform and its inverse~\cite{local-schur}. Both Alice and Bob use $O(n)$ local qubits (Appendix~\ref{app:local-cost}).
We stress that, in applications such as remote sensing and secure cloud computation, the quantum link between sites may be the limiting resource. Attaining the optimal communication rate can justify a substantially larger local gate count.

\smallskip

\noindent\textit{The ultimate limit of the parallel query model.}
We have shown that Bob can implement $U^{\otimes n}$ on Alice's state by a protocol that queries $U$ sequentially in multiple blocks. It is natural to ask whether the Holevo limit can still be achieved by a parallel query protocol, where Bob queries $U$ in the form $U^{\otimes n}$. We answer this question negatively by proving a general lower bound on the cost.

For clarity, we define a \emph{query block} as the maximal nonempty sequence of Bob's queries to $U$ during which Alice and Bob exchange no messages. Bob may apply the queries in parallel or interleave them with arbitrary local operations. Let $n_1,\ldots,n_k$ count the queries in the $k$ blocks. A \emph{gap} is the interval after the last query of one block and before the first query of the next. Let $a$ and $b$ count the qubits sent across these gaps from Alice to Bob and from Bob to Alice, respectively, excluding initial and final messages. When $k=1$, $a=b=0$.
\begin{theo}[Communication cost of multiblock protocols]\label{theo1}
Any protocol with $\eta_n\to0$ satisfies
\begin{multline*}
 C(n)\ge\tfrac72\log_2 n-\min\big\{a,b,\\
 3\log_2(n-n_1+1),\,\tfrac32\log_2(n-n_k+1)\big\}-O(1).
\end{multline*}
\end{theo}
The proof can be found in Appendix~\ref{app:optimality}.
A parallel query protocol is a special case of a single-block protocol, which also allows arbitrary local operations between queries.
For $k=1$, the minimum vanishes, giving  $C(n)\ge\tfrac72\log_2 n-O(1)$. 
The optimal protocol is to apply the coherent round trip without spin splitting: in the leading order, sending the index $j$ and erasing it via coherent round trips costs $\log_2 n$ in total, sending $\spc{R}_j$ forth and back requires $2\log_2 n$, and establishing the Bell pairs for the coherent round trip costs $(1/2)\log_2 n$. 

\begin{cor}
    When Bob's only access to the unknown qubit gate is $U^{\otimes n}$, the optimal communication cost for compression is $(7/2)\log_2 n$ in the leading order.
\end{cor}
We remark that the $(7/2)\log_2 n$ protocol produces $(1/2)\log_2 n$ shared Bell pairs, which can be used by subsequent calls of the same protocol, and the marginal cost per additional call is $3\log_2 n$.
In this view, the Holevo limit can be recovered in the parallel-query model when considering an extended application scenario of compressing $U_1^{\otimes n},U_2^{\otimes n},\dots$ subsequently for different qubit gates $U_1,U_2,\dots$.

Theorem~\ref{theo1} also bounds the number of blocks needed to achieve the Holevo limit when the return communication per gap is bounded.
At cost $C(n)\le 3\log_2 n+O(\log_2\log_2 n)$, the theorem gives $\min\{a,b\}\ge\tfrac12\log_2 n-O(\log_2\log_2 n)$, so this many qubits must cross the gaps in each direction.
If at most one qubit returns to Alice in each gap, then $b\le k-1$. Reaching $3\log_2 n+O(\log_2\log_2 n)$ requires $k\ge\tfrac12\log_2 n-O(\log_2\log_2 n)$ under this constraint. The protocol of Theorem~\ref{thm:result} attains this block count to leading order.

\smallskip

\noindent\textit{Conclusion.} We have addressed the problem of compressing $n$ parallel queries to an unknown qubit gate, identifying the optimal communication rate to be the Holevo limit $3\log_2 n$, or $(7/2)\log_2 n$ under the parallel-query model.

Naturally, the next step is to generalize the result to arbitrary $d$-dimensional quantum gates, for which the Holevo bound in Eq.~\eqref{eq:holevo} suggests a minimal cost of $(d^2-1)\log_2 n$ qubits. This will be proved in a subsequent work~\cite{yangwangInPreparation}.
Moreover, the error of the protocol may affect the performance of the subsequent task. For sensing, although a vanishing error $\eta_n$ only has a negligible impact on regional estimators (such as the size of the confidence interval~\cite{yang2018prsaquantum}), some error measures require $\eta_n$ to vanish faster. Whether the Holevo limit is attainable with a more stringent error criterion or when allowed a chance of failure~\cite{repmatch} remains a meaningful open question.

\medskip

\noindent
\textit{Acknowledgments.} YY acknowledges the support of Guangdong Provincial Quantum Science Strategic Initiative via Project GDZX2605003, the National Natural Science Foundation of China via the Excellent Young Scientists Fund (Hong Kong and Macau) Project 12322516, and the Research Grants Council (RGC) of Hong Kong SAR via the NSFC/RGC Joint Research Scheme N\_HKU7107/24 and the General Research Fund (GRF) grant 17305625.

\smallskip

\noindent
\textit{AI Usage.} AI tools (ChatGPT 6.0 and 6.2) were used in the preparation of this work, mainly for proving technical lemmas, generating figures, and language editing. The authors take full responsibility for the content.

\addtocontents{toc}{\protect\iffalse}

\bibliography{gate-compression}

\begin{thebibliography}{37}%
\makeatletter
\providecommand \@ifxundefined [1]{%
 \@ifx{#1\undefined}
}%
\providecommand \@ifnum [1]{%
 \ifnum #1\expandafter \@firstoftwo
 \else \expandafter \@secondoftwo
 \fi
}%
\providecommand \@ifx [1]{%
 \ifx #1\expandafter \@firstoftwo
 \else \expandafter \@secondoftwo
 \fi
}%
\providecommand \natexlab [1]{#1}%
\providecommand \enquote  [1]{``#1''}%
\providecommand \bibnamefont  [1]{#1}%
\providecommand \bibfnamefont [1]{#1}%
\providecommand \citenamefont [1]{#1}%
\providecommand \href@noop [0]{\@secondoftwo}%
\providecommand \href [0]{\begingroup \@sanitize@url \@href}%
\providecommand \@href[1]{\@@startlink{#1}\@@href}%
\providecommand \@@href[1]{\endgroup#1\@@endlink}%
\providecommand \@sanitize@url [0]{\catcode `\\12\catcode `\$12\catcode
  `\&12\catcode `\#12\catcode `\^12\catcode `\_12\catcode `\%12\relax}%
\providecommand \@@startlink[1]{}%
\providecommand \@@endlink[0]{}%
\providecommand \url  [0]{\begingroup\@sanitize@url \@url }%
\providecommand \@url [1]{\endgroup\@href {#1}{\urlprefix }}%
\providecommand \urlprefix  [0]{URL }%
\providecommand \Eprint [0]{\href }%
\providecommand \doibase [0]{https://doi.org/}%
\providecommand \selectlanguage [0]{\@gobble}%
\providecommand \bibinfo  [0]{\@secondoftwo}%
\providecommand \bibfield  [0]{\@secondoftwo}%
\providecommand \translation [1]{[#1]}%
\providecommand \BibitemOpen [0]{}%
\providecommand \bibitemStop [0]{}%
\providecommand \bibitemNoStop [0]{.\EOS\space}%
\providecommand \EOS [0]{\spacefactor3000\relax}%
\providecommand \BibitemShut  [1]{\csname bibitem#1\endcsname}%
\let\auto@bib@innerbib\@empty
\bibitem [{\citenamefont {Baumgratz}\ and\ \citenamefont
  {Datta}(2016)}]{baumgratz2016field}%
  \BibitemOpen
  \bibfield  {author} {\bibinfo {author} {\bibfnamefont {T.}~\bibnamefont
  {Baumgratz}}\ and\ \bibinfo {author} {\bibfnamefont {A.}~\bibnamefont
  {Datta}},\ }\bibfield  {title} {\bibinfo {title} {Quantum enhanced estimation
  of a multidimensional field},\ }\href
  {https://doi.org/10.1103/PhysRevLett.116.030801} {\bibfield  {journal}
  {\bibinfo  {journal} {Phys. Rev. Lett.}\ }\textbf {\bibinfo {volume} {116}},\
  \bibinfo {pages} {030801} (\bibinfo {year} {2016})}\BibitemShut {NoStop}%
\bibitem [{\citenamefont {Zhang}\ \emph {et~al.}(2026)\citenamefont {Zhang},
  \citenamefont {Wang}, \citenamefont {Hai}, \citenamefont {Zhang},
  \citenamefont {Chu}, \citenamefont {Jiang}, \citenamefont {Huang},
  \citenamefont {Liang}, \citenamefont {Qiu}, \citenamefont {Sun},
  \citenamefont {Tao}, \citenamefont {Zhang}, \citenamefont {Zhou},
  \citenamefont {Chen}, \citenamefont {Guo}, \citenamefont {Linpeng},
  \citenamefont {Liu}, \citenamefont {Ren}, \citenamefont {Zhong},
  \citenamefont {Niu}, \citenamefont {Yuan},\ and\ \citenamefont
  {Yu}}]{zhang2026network}%
  \BibitemOpen
  \bibfield  {author} {\bibinfo {author} {\bibfnamefont {J.}~\bibnamefont
  {Zhang}}, \bibinfo {author} {\bibfnamefont {L.}~\bibnamefont {Wang}},
  \bibinfo {author} {\bibfnamefont {Y.-J.}\ \bibnamefont {Hai}}, \bibinfo
  {author} {\bibfnamefont {J.}~\bibnamefont {Zhang}}, \bibinfo {author}
  {\bibfnamefont {J.}~\bibnamefont {Chu}}, \bibinfo {author} {\bibfnamefont
  {J.}~\bibnamefont {Jiang}}, \bibinfo {author} {\bibfnamefont
  {W.}~\bibnamefont {Huang}}, \bibinfo {author} {\bibfnamefont
  {Y.}~\bibnamefont {Liang}}, \bibinfo {author} {\bibfnamefont
  {J.}~\bibnamefont {Qiu}}, \bibinfo {author} {\bibfnamefont {X.}~\bibnamefont
  {Sun}}, \bibinfo {author} {\bibfnamefont {Z.}~\bibnamefont {Tao}}, \bibinfo
  {author} {\bibfnamefont {L.}~\bibnamefont {Zhang}}, \bibinfo {author}
  {\bibfnamefont {Y.}~\bibnamefont {Zhou}}, \bibinfo {author} {\bibfnamefont
  {Y.}~\bibnamefont {Chen}}, \bibinfo {author} {\bibfnamefont {W.}~\bibnamefont
  {Guo}}, \bibinfo {author} {\bibfnamefont {X.}~\bibnamefont {Linpeng}},
  \bibinfo {author} {\bibfnamefont {S.}~\bibnamefont {Liu}}, \bibinfo {author}
  {\bibfnamefont {W.}~\bibnamefont {Ren}}, \bibinfo {author} {\bibfnamefont
  {Y.}~\bibnamefont {Zhong}}, \bibinfo {author} {\bibfnamefont
  {J.}~\bibnamefont {Niu}}, \bibinfo {author} {\bibfnamefont {H.}~\bibnamefont
  {Yuan}},\ and\ \bibinfo {author} {\bibfnamefont {D.}~\bibnamefont {Yu}},\
  }\bibfield  {title} {\bibinfo {title} {Distributed multi-parameter quantum
  metrology with a superconducting quantum network},\ }\href
  {https://doi.org/10.1038/s41467-026-68535-9} {\bibfield  {journal} {\bibinfo
  {journal} {Nat. Commun.}\ }\textbf {\bibinfo {volume} {17}},\ \bibinfo
  {pages} {1825} (\bibinfo {year} {2026})}\BibitemShut {NoStop}%
\bibitem [{\citenamefont {Garc{\'i}a-Alonso}\ \emph {et~al.}(2022)\citenamefont
  {Garc{\'i}a-Alonso}, \citenamefont {Rojo}, \citenamefont {Valencia},
  \citenamefont {Moguel}, \citenamefont {Berrocal},\ and\ \citenamefont
  {Murillo}}]{garcia2022quantum}%
  \BibitemOpen
  \bibfield  {author} {\bibinfo {author} {\bibfnamefont {J.}~\bibnamefont
  {Garc{\'i}a-Alonso}}, \bibinfo {author} {\bibfnamefont {J.}~\bibnamefont
  {Rojo}}, \bibinfo {author} {\bibfnamefont {D.}~\bibnamefont {Valencia}},
  \bibinfo {author} {\bibfnamefont {E.}~\bibnamefont {Moguel}}, \bibinfo
  {author} {\bibfnamefont {J.}~\bibnamefont {Berrocal}},\ and\ \bibinfo
  {author} {\bibfnamefont {J.~M.}\ \bibnamefont {Murillo}},\ }\bibfield
  {title} {\bibinfo {title} {Quantum software as a service through a quantum
  api gateway},\ }\href {https://doi.org/10.1109/MIC.2021.3132688} {\bibfield
  {journal} {\bibinfo  {journal} {IEEE Internet Computing}\ }\textbf {\bibinfo
  {volume} {26}},\ \bibinfo {pages} {34} (\bibinfo {year} {2022})}\BibitemShut
  {NoStop}%
\bibitem [{\citenamefont {Nguyen}\ \emph {et~al.}(2024)\citenamefont {Nguyen},
  \citenamefont {Usman},\ and\ \citenamefont {Buyya}}]{nguyen2024qfaas}%
  \BibitemOpen
  \bibfield  {author} {\bibinfo {author} {\bibfnamefont {H.~T.}\ \bibnamefont
  {Nguyen}}, \bibinfo {author} {\bibfnamefont {M.}~\bibnamefont {Usman}},\ and\
  \bibinfo {author} {\bibfnamefont {R.}~\bibnamefont {Buyya}},\ }\bibfield
  {title} {\bibinfo {title} {{QFaaS}: A serverless function-as-a-service
  framework for quantum computing},\ }\href
  {https://doi.org/10.1016/j.future.2024.01.018} {\bibfield  {journal}
  {\bibinfo  {journal} {Future Generation Computer Systems}\ }\textbf {\bibinfo
  {volume} {154}},\ \bibinfo {pages} {281} (\bibinfo {year}
  {2024})}\BibitemShut {NoStop}%
\bibitem [{\citenamefont {Main}\ \emph {et~al.}(2025)\citenamefont {Main},
  \citenamefont {Drmota}, \citenamefont {Nadlinger}, \citenamefont {Ainley},
  \citenamefont {Agrawal}, \citenamefont {Nichol}, \citenamefont {Srinivas},
  \citenamefont {Araneda},\ and\ \citenamefont {Lucas}}]{main2025distributed}%
  \BibitemOpen
  \bibfield  {author} {\bibinfo {author} {\bibfnamefont {D.}~\bibnamefont
  {Main}}, \bibinfo {author} {\bibfnamefont {P.}~\bibnamefont {Drmota}},
  \bibinfo {author} {\bibfnamefont {D.~P.}\ \bibnamefont {Nadlinger}}, \bibinfo
  {author} {\bibfnamefont {E.~M.}\ \bibnamefont {Ainley}}, \bibinfo {author}
  {\bibfnamefont {A.}~\bibnamefont {Agrawal}}, \bibinfo {author} {\bibfnamefont
  {B.~C.}\ \bibnamefont {Nichol}}, \bibinfo {author} {\bibfnamefont
  {R.}~\bibnamefont {Srinivas}}, \bibinfo {author} {\bibfnamefont
  {G.}~\bibnamefont {Araneda}},\ and\ \bibinfo {author} {\bibfnamefont {D.~M.}\
  \bibnamefont {Lucas}},\ }\bibfield  {title} {\bibinfo {title} {Distributed
  quantum computing across an optical network link},\ }\href
  {https://doi.org/10.1038/s41586-024-08404-x} {\bibfield  {journal} {\bibinfo
  {journal} {Nature}\ }\textbf {\bibinfo {volume} {638}},\ \bibinfo {pages}
  {383} (\bibinfo {year} {2025})}\BibitemShut {NoStop}%
\bibitem [{\citenamefont {Zheng}\ \emph {et~al.}(2024)\citenamefont {Zheng},
  \citenamefont {Yu},\ and\ \citenamefont {Wang}}]{zheng2024comparison}%
  \BibitemOpen
  \bibfield  {author} {\bibinfo {author} {\bibfnamefont {C.}~\bibnamefont
  {Zheng}}, \bibinfo {author} {\bibfnamefont {X.}~\bibnamefont {Yu}},\ and\
  \bibinfo {author} {\bibfnamefont {K.}~\bibnamefont {Wang}},\ }\bibfield
  {title} {\bibinfo {title} {Cross-platform comparison of arbitrary quantum
  processes},\ }\href {https://doi.org/10.1038/s41534-023-00797-3} {\bibfield
  {journal} {\bibinfo  {journal} {npj Quantum Inf.}\ }\textbf {\bibinfo
  {volume} {10}},\ \bibinfo {pages} {4} (\bibinfo {year} {2024})}\BibitemShut
  {NoStop}%
\bibitem [{\citenamefont {Hashimoto}\ \emph {et~al.}(2026)\citenamefont
  {Hashimoto}, \citenamefont {Soeda},\ and\ \citenamefont
  {Murao}}]{hashimoto2022comparison}%
  \BibitemOpen
  \bibfield  {author} {\bibinfo {author} {\bibfnamefont {Y.}~\bibnamefont
  {Hashimoto}}, \bibinfo {author} {\bibfnamefont {A.}~\bibnamefont {Soeda}},\
  and\ \bibinfo {author} {\bibfnamefont {M.}~\bibnamefont {Murao}},\ }\href
  {https://doi.org/10.48550/arXiv.2208.12519} {\bibinfo {title} {Comparison of
  unknown unitary channels with multiple queries}} (\bibinfo {year} {2026}),\
  \Eprint {https://arxiv.org/abs/2208.12519v2} {arXiv:2208.12519v2 [quant-ph]}
  \BibitemShut {NoStop}%
\bibitem [{\citenamefont {Plesch}\ and\ \citenamefont
  {Bu{\v{z}}ek}(2010)}]{plesch2010efficient}%
  \BibitemOpen
  \bibfield  {author} {\bibinfo {author} {\bibfnamefont {M.}~\bibnamefont
  {Plesch}}\ and\ \bibinfo {author} {\bibfnamefont {V.}~\bibnamefont
  {Bu{\v{z}}ek}},\ }\bibfield  {title} {\bibinfo {title} {Efficient compression
  of quantum information},\ }\href {https://doi.org/10.1103/PhysRevA.81.032317}
  {\bibfield  {journal} {\bibinfo  {journal} {Phys. Rev. A}\ }\textbf {\bibinfo
  {volume} {81}},\ \bibinfo {pages} {032317} (\bibinfo {year}
  {2010})}\BibitemShut {NoStop}%
\bibitem [{\citenamefont {Blume-Kohout}\ \emph {et~al.}(2013)\citenamefont
  {Blume-Kohout}, \citenamefont {Croke},\ and\ \citenamefont
  {Zwolak}}]{blumekohout2013gathering}%
  \BibitemOpen
  \bibfield  {author} {\bibinfo {author} {\bibfnamefont {R.}~\bibnamefont
  {Blume-Kohout}}, \bibinfo {author} {\bibfnamefont {S.}~\bibnamefont
  {Croke}},\ and\ \bibinfo {author} {\bibfnamefont {M.}~\bibnamefont
  {Zwolak}},\ }\bibfield  {title} {\bibinfo {title} {Quantum data gathering},\
  }\href {https://doi.org/10.1038/srep01800} {\bibfield  {journal} {\bibinfo
  {journal} {Sci. Rep.}\ }\textbf {\bibinfo {volume} {3}},\ \bibinfo {pages}
  {1800} (\bibinfo {year} {2013})}\BibitemShut {NoStop}%
\bibitem [{\citenamefont {Rozema}\ \emph {et~al.}(2014)\citenamefont {Rozema},
  \citenamefont {Mahler}, \citenamefont {Hayat}, \citenamefont {Turner},\ and\
  \citenamefont {Steinberg}}]{rozema2014quantum}%
  \BibitemOpen
  \bibfield  {author} {\bibinfo {author} {\bibfnamefont {L.~A.}\ \bibnamefont
  {Rozema}}, \bibinfo {author} {\bibfnamefont {D.~H.}\ \bibnamefont {Mahler}},
  \bibinfo {author} {\bibfnamefont {A.}~\bibnamefont {Hayat}}, \bibinfo
  {author} {\bibfnamefont {P.~S.}\ \bibnamefont {Turner}},\ and\ \bibinfo
  {author} {\bibfnamefont {A.~M.}\ \bibnamefont {Steinberg}},\ }\bibfield
  {title} {\bibinfo {title} {Quantum data compression of a qubit ensemble},\
  }\href {https://doi.org/10.1103/PhysRevLett.113.160504} {\bibfield  {journal}
  {\bibinfo  {journal} {Phys. Rev. Lett.}\ }\textbf {\bibinfo {volume} {113}},\
  \bibinfo {pages} {160504} (\bibinfo {year} {2014})}\BibitemShut {NoStop}%
\bibitem [{\citenamefont {Yang}\ \emph
  {et~al.}(2016{\natexlab{a}})\citenamefont {Yang}, \citenamefont
  {Chiribella},\ and\ \citenamefont {Ebler}}]{yang2016prlefficient}%
  \BibitemOpen
  \bibfield  {author} {\bibinfo {author} {\bibfnamefont {Y.}~\bibnamefont
  {Yang}}, \bibinfo {author} {\bibfnamefont {G.}~\bibnamefont {Chiribella}},\
  and\ \bibinfo {author} {\bibfnamefont {D.}~\bibnamefont {Ebler}},\ }\bibfield
   {title} {\bibinfo {title} {Efficient quantum compression for ensembles of
  identically prepared mixed states},\ }\href
  {https://doi.org/10.1103/PhysRevLett.116.080501} {\bibfield  {journal}
  {\bibinfo  {journal} {Phys. Rev. Lett.}\ }\textbf {\bibinfo {volume} {116}},\
  \bibinfo {pages} {080501} (\bibinfo {year} {2016}{\natexlab{a}})}\BibitemShut
  {NoStop}%
\bibitem [{\citenamefont {Yang}\ \emph
  {et~al.}(2016{\natexlab{b}})\citenamefont {Yang}, \citenamefont
  {Chiribella},\ and\ \citenamefont {Hayashi}}]{yang2016prlyang}%
  \BibitemOpen
  \bibfield  {author} {\bibinfo {author} {\bibfnamefont {Y.}~\bibnamefont
  {Yang}}, \bibinfo {author} {\bibfnamefont {G.}~\bibnamefont {Chiribella}},\
  and\ \bibinfo {author} {\bibfnamefont {M.}~\bibnamefont {Hayashi}},\
  }\bibfield  {title} {\bibinfo {title} {Optimal compression for identically
  prepared qubit states},\ }\href
  {https://doi.org/10.1103/PhysRevLett.117.090502} {\bibfield  {journal}
  {\bibinfo  {journal} {Phys. Rev. Lett.}\ }\textbf {\bibinfo {volume} {117}},\
  \bibinfo {pages} {090502} (\bibinfo {year} {2016}{\natexlab{b}})}\BibitemShut
  {NoStop}%
\bibitem [{\citenamefont {Yang}\ \emph
  {et~al.}(2018{\natexlab{a}})\citenamefont {Yang}, \citenamefont
  {Chiribella},\ and\ \citenamefont {Hayashi}}]{yang2018prsaquantum}%
  \BibitemOpen
  \bibfield  {author} {\bibinfo {author} {\bibfnamefont {Y.}~\bibnamefont
  {Yang}}, \bibinfo {author} {\bibfnamefont {G.}~\bibnamefont {Chiribella}},\
  and\ \bibinfo {author} {\bibfnamefont {M.}~\bibnamefont {Hayashi}},\
  }\bibfield  {title} {\bibinfo {title} {Quantum stopwatch: how to store time
  in a quantum memory},\ }\href {https://doi.org/10.1098/rspa.2017.0773}
  {\bibfield  {journal} {\bibinfo  {journal} {Proc. R. Soc. A}\ }\textbf
  {\bibinfo {volume} {474}},\ \bibinfo {pages} {20170773} (\bibinfo {year}
  {2018}{\natexlab{a}})}\BibitemShut {NoStop}%
\bibitem [{\citenamefont {Yang}\ \emph
  {et~al.}(2018{\natexlab{b}})\citenamefont {Yang}, \citenamefont
  {Chiribella},\ and\ \citenamefont {Hayashi}}]{yang2018clocks}%
  \BibitemOpen
  \bibfield  {author} {\bibinfo {author} {\bibfnamefont {Y.}~\bibnamefont
  {Yang}}, \bibinfo {author} {\bibfnamefont {G.}~\bibnamefont {Chiribella}},\
  and\ \bibinfo {author} {\bibfnamefont {M.}~\bibnamefont {Hayashi}},\
  }\bibfield  {title} {\bibinfo {title} {Compression for qubit clocks},\ }in\
  \href {https://doi.org/10.1109/ISIT.2018.8437783} {\emph {\bibinfo
  {booktitle} {2018 IEEE International Symposium on Information Theory
  (ISIT)}}}\ (\bibinfo  {publisher} {IEEE},\ \bibinfo {year} {2018})\ pp.\
  \bibinfo {pages} {2476--2480}\BibitemShut {NoStop}%
\bibitem [{\citenamefont {Yang}\ \emph
  {et~al.}(2018{\natexlab{c}})\citenamefont {Yang}, \citenamefont {Bai},
  \citenamefont {Chiribella},\ and\ \citenamefont
  {Hayashi}}]{yang2018titcompression}%
  \BibitemOpen
  \bibfield  {author} {\bibinfo {author} {\bibfnamefont {Y.}~\bibnamefont
  {Yang}}, \bibinfo {author} {\bibfnamefont {G.}~\bibnamefont {Bai}}, \bibinfo
  {author} {\bibfnamefont {G.}~\bibnamefont {Chiribella}},\ and\ \bibinfo
  {author} {\bibfnamefont {M.}~\bibnamefont {Hayashi}},\ }\bibfield  {title}
  {\bibinfo {title} {Compression for quantum population coding},\ }\href
  {https://doi.org/10.1109/TIT.2017.2788407} {\bibfield  {journal} {\bibinfo
  {journal} {IEEE Trans. Inf. Theory}\ }\textbf {\bibinfo {volume} {64}},\
  \bibinfo {pages} {4766} (\bibinfo {year} {2018}{\natexlab{c}})}\BibitemShut
  {NoStop}%
\bibitem [{\citenamefont {Yang}(2025)}]{yang2025shallow}%
  \BibitemOpen
  \bibfield  {author} {\bibinfo {author} {\bibfnamefont {Y.}~\bibnamefont
  {Yang}},\ }\bibfield  {title} {\bibinfo {title} {Compression of quantum
  shallow-circuit states},\ }\href
  {https://doi.org/10.1103/PhysRevLett.134.010603} {\bibfield  {journal}
  {\bibinfo  {journal} {Phys. Rev. Lett.}\ }\textbf {\bibinfo {volume} {134}},\
  \bibinfo {pages} {010603} (\bibinfo {year} {2025})}\BibitemShut {NoStop}%
\bibitem [{\citenamefont {Hayden}\ \emph
  {et~al.}(2026{\natexlab{a}})\citenamefont {Hayden}, \citenamefont {Maloney},
  \citenamefont {Wang},\ and\ \citenamefont {Yang}}]{hayden2026freeentropy}%
  \BibitemOpen
  \bibfield  {author} {\bibinfo {author} {\bibfnamefont {P.}~\bibnamefont
  {Hayden}}, \bibinfo {author} {\bibfnamefont {A.}~\bibnamefont {Maloney}},
  \bibinfo {author} {\bibfnamefont {J.}~\bibnamefont {Wang}},\ and\ \bibinfo
  {author} {\bibfnamefont {Y.}~\bibnamefont {Yang}},\ }\href
  {https://doi.org/10.48550/arXiv.2610.06741} {\bibinfo {title} {Free entropy
  and quantum minimum description length}} (\bibinfo {year}
  {2026}{\natexlab{a}}),\ \Eprint {https://arxiv.org/abs/2610.06741}
  {arXiv:2610.06741 [quant-ph]} \BibitemShut {NoStop}%
\bibitem [{\citenamefont {Hayden}\ \emph
  {et~al.}(2026{\natexlab{b}})\citenamefont {Hayden}, \citenamefont {Maloney},
  \citenamefont {Wang},\ and\ \citenamefont {Yang}}]{hayden2026density}%
  \BibitemOpen
  \bibfield  {author} {\bibinfo {author} {\bibfnamefont {P.}~\bibnamefont
  {Hayden}}, \bibinfo {author} {\bibfnamefont {A.}~\bibnamefont {Maloney}},
  \bibinfo {author} {\bibfnamefont {J.}~\bibnamefont {Wang}},\ and\ \bibinfo
  {author} {\bibfnamefont {Y.}~\bibnamefont {Yang}},\ }\href
  {https://doi.org/10.48550/arXiv.2610.06742} {\bibinfo {title} {Quantum
  minimum description of density matrices}} (\bibinfo {year}
  {2026}{\natexlab{b}}),\ \Eprint {https://arxiv.org/abs/2610.06742}
  {arXiv:2610.06742 [quant-ph]} \BibitemShut {NoStop}%
\bibitem [{\citenamefont {Holevo}(1973)}]{holevo1973}%
  \BibitemOpen
  \bibfield  {author} {\bibinfo {author} {\bibfnamefont {A.~S.}\ \bibnamefont
  {Holevo}},\ }\bibfield  {title} {\bibinfo {title} {Bounds for the quantity of
  information transmitted by a quantum communication channel},\ }\href
  {https://www.mathnet.ru/eng/ppi903} {\bibfield  {journal} {\bibinfo
  {journal} {Probl. Inf. Transm.}\ }\textbf {\bibinfo {volume} {9}},\ \bibinfo
  {pages} {177} (\bibinfo {year} {1973})}\BibitemShut {NoStop}%
\bibitem [{\citenamefont {Giovannetti}\ \emph {et~al.}(2006)\citenamefont
  {Giovannetti}, \citenamefont {Lloyd},\ and\ \citenamefont
  {Maccone}}]{giovannetti2006}%
  \BibitemOpen
  \bibfield  {author} {\bibinfo {author} {\bibfnamefont {V.}~\bibnamefont
  {Giovannetti}}, \bibinfo {author} {\bibfnamefont {S.}~\bibnamefont {Lloyd}},\
  and\ \bibinfo {author} {\bibfnamefont {L.}~\bibnamefont {Maccone}},\
  }\bibfield  {title} {\bibinfo {title} {Quantum metrology},\ }\href
  {https://doi.org/10.1103/PhysRevLett.96.010401} {\bibfield  {journal}
  {\bibinfo  {journal} {Phys. Rev. Lett.}\ }\textbf {\bibinfo {volume} {96}},\
  \bibinfo {pages} {010401} (\bibinfo {year} {2006})}\BibitemShut {NoStop}%
\bibitem [{\citenamefont {Chiribella}\ \emph {et~al.}(2004)\citenamefont
  {Chiribella}, \citenamefont {D’Ariano}, \citenamefont {Perinotti},\ and\
  \citenamefont {Sacchi}}]{chiribella2004efficient}%
  \BibitemOpen
  \bibfield  {author} {\bibinfo {author} {\bibfnamefont {G.}~\bibnamefont
  {Chiribella}}, \bibinfo {author} {\bibfnamefont {G.}~\bibnamefont
  {D’Ariano}}, \bibinfo {author} {\bibfnamefont {P.}~\bibnamefont
  {Perinotti}},\ and\ \bibinfo {author} {\bibfnamefont {M.}~\bibnamefont
  {Sacchi}},\ }\bibfield  {title} {\bibinfo {title} {Efficient use of quantum
  resources for the transmission of a reference frame},\ }\href
  {https://doi.org/10.1103/PhysRevLett.93.180503} {\bibfield  {journal}
  {\bibinfo  {journal} {Phs. Rev. Lett.}\ }\textbf {\bibinfo {volume} {93}},\
  \bibinfo {pages} {180503} (\bibinfo {year} {2004})}\BibitemShut {NoStop}%
\bibitem [{\citenamefont {Yang}\ \emph
  {et~al.}(2020{\natexlab{a}})\citenamefont {Yang}, \citenamefont
  {Chiribella},\ and\ \citenamefont {Hayashi}}]{processcost}%
  \BibitemOpen
  \bibfield  {author} {\bibinfo {author} {\bibfnamefont {Y.}~\bibnamefont
  {Yang}}, \bibinfo {author} {\bibfnamefont {G.}~\bibnamefont {Chiribella}},\
  and\ \bibinfo {author} {\bibfnamefont {M.}~\bibnamefont {Hayashi}},\
  }\bibfield  {title} {\bibinfo {title} {Communication cost of quantum
  processes},\ }\href {https://doi.org/10.1109/JSAIT.2020.3016061} {\bibfield
  {journal} {\bibinfo  {journal} {IEEE J. Sel. Areas Inf. Theory}\ }\textbf
  {\bibinfo {volume} {1}},\ \bibinfo {pages} {387} (\bibinfo {year}
  {2020}{\natexlab{a}})}\BibitemShut {NoStop}%
\bibitem [{\citenamefont {Bae}\ and\ \citenamefont
  {Ac{\'i}n}(2006)}]{bae2006cloning}%
  \BibitemOpen
  \bibfield  {author} {\bibinfo {author} {\bibfnamefont {J.}~\bibnamefont
  {Bae}}\ and\ \bibinfo {author} {\bibfnamefont {A.}~\bibnamefont {Ac{\'i}n}},\
  }\bibfield  {title} {\bibinfo {title} {Asymptotic quantum cloning is state
  estimation},\ }\href {https://doi.org/10.1103/PhysRevLett.97.030402}
  {\bibfield  {journal} {\bibinfo  {journal} {Phys. Rev. Lett.}\ }\textbf
  {\bibinfo {volume} {97}},\ \bibinfo {pages} {030402} (\bibinfo {year}
  {2006})}\BibitemShut {NoStop}%
\bibitem [{\citenamefont {Chiribella}\ and\ \citenamefont
  {D'Ariano}(2006)}]{chiribella2006classical}%
  \BibitemOpen
  \bibfield  {author} {\bibinfo {author} {\bibfnamefont {G.}~\bibnamefont
  {Chiribella}}\ and\ \bibinfo {author} {\bibfnamefont {G.~M.}\ \bibnamefont
  {D'Ariano}},\ }\bibfield  {title} {\bibinfo {title} {Quantum information
  becomes classical when distributed to many users},\ }\href
  {https://doi.org/10.1103/PhysRevLett.97.250503} {\bibfield  {journal}
  {\bibinfo  {journal} {Phys. Rev. Lett.}\ }\textbf {\bibinfo {volume} {97}},\
  \bibinfo {pages} {250503} (\bibinfo {year} {2006})}\BibitemShut {NoStop}%
\bibitem [{\citenamefont {Chiribella}\ and\ \citenamefont
  {Yang}(2016)}]{chiribella2016superreplication}%
  \BibitemOpen
  \bibfield  {author} {\bibinfo {author} {\bibfnamefont {G.}~\bibnamefont
  {Chiribella}}\ and\ \bibinfo {author} {\bibfnamefont {Y.}~\bibnamefont
  {Yang}},\ }\bibfield  {title} {\bibinfo {title} {Quantum superreplication of
  states and gates},\ }\href {https://doi.org/10.1007/s11467-016-0556-7}
  {\bibfield  {journal} {\bibinfo  {journal} {Front. Phys.}\ }\textbf {\bibinfo
  {volume} {11}},\ \bibinfo {pages} {110304} (\bibinfo {year}
  {2016})}\BibitemShut {NoStop}%
\bibitem [{\citenamefont {Bisio}\ \emph {et~al.}(2010)\citenamefont {Bisio},
  \citenamefont {Chiribella}, \citenamefont {D'Ariano}, \citenamefont
  {Facchini},\ and\ \citenamefont {Perinotti}}]{bisio2010learning}%
  \BibitemOpen
  \bibfield  {author} {\bibinfo {author} {\bibfnamefont {A.}~\bibnamefont
  {Bisio}}, \bibinfo {author} {\bibfnamefont {G.}~\bibnamefont {Chiribella}},
  \bibinfo {author} {\bibfnamefont {G.~M.}\ \bibnamefont {D'Ariano}}, \bibinfo
  {author} {\bibfnamefont {S.}~\bibnamefont {Facchini}},\ and\ \bibinfo
  {author} {\bibfnamefont {P.}~\bibnamefont {Perinotti}},\ }\bibfield  {title}
  {\bibinfo {title} {Optimal quantum learning of a unitary transformation},\
  }\href {https://doi.org/10.1103/PhysRevA.81.032324} {\bibfield  {journal}
  {\bibinfo  {journal} {Phys. Rev. A}\ }\textbf {\bibinfo {volume} {81}},\
  \bibinfo {pages} {032324} (\bibinfo {year} {2010})}\BibitemShut {NoStop}%
\bibitem [{\citenamefont {Yang}\ \emph
  {et~al.}(2020{\natexlab{b}})\citenamefont {Yang}, \citenamefont {Renner},\
  and\ \citenamefont {Chiribella}}]{yang2020programming}%
  \BibitemOpen
  \bibfield  {author} {\bibinfo {author} {\bibfnamefont {Y.}~\bibnamefont
  {Yang}}, \bibinfo {author} {\bibfnamefont {R.}~\bibnamefont {Renner}},\ and\
  \bibinfo {author} {\bibfnamefont {G.}~\bibnamefont {Chiribella}},\ }\bibfield
   {title} {\bibinfo {title} {Optimal universal programming of unitary gates},\
  }\href {https://doi.org/10.1103/PhysRevLett.125.210501} {\bibfield  {journal}
  {\bibinfo  {journal} {Phys. Rev. Lett.}\ }\textbf {\bibinfo {volume} {125}},\
  \bibinfo {pages} {210501} (\bibinfo {year} {2020}{\natexlab{b}})}\BibitemShut
  {NoStop}%
\bibitem [{\citenamefont {Bacon}\ \emph {et~al.}(2006)\citenamefont {Bacon},
  \citenamefont {Chuang},\ and\ \citenamefont {Harrow}}]{local-schur}%
  \BibitemOpen
  \bibfield  {author} {\bibinfo {author} {\bibfnamefont {D.}~\bibnamefont
  {Bacon}}, \bibinfo {author} {\bibfnamefont {I.~L.}\ \bibnamefont {Chuang}},\
  and\ \bibinfo {author} {\bibfnamefont {A.~W.}\ \bibnamefont {Harrow}},\
  }\bibfield  {title} {\bibinfo {title} {Efficient quantum circuits for {Schur}
  and {Clebsch--Gordan} transforms},\ }\href
  {https://doi.org/10.1103/PhysRevLett.97.170502} {\bibfield  {journal}
  {\bibinfo  {journal} {Phys. Rev. Lett.}\ }\textbf {\bibinfo {volume} {97}},\
  \bibinfo {pages} {170502} (\bibinfo {year} {2006})}\BibitemShut {NoStop}%
\bibitem [{\citenamefont {Chiribella}\ \emph {et~al.}(2015)\citenamefont
  {Chiribella}, \citenamefont {Yang},\ and\ \citenamefont {Huang}}]{superrep}%
  \BibitemOpen
  \bibfield  {author} {\bibinfo {author} {\bibfnamefont {G.}~\bibnamefont
  {Chiribella}}, \bibinfo {author} {\bibfnamefont {Y.}~\bibnamefont {Yang}},\
  and\ \bibinfo {author} {\bibfnamefont {C.}~\bibnamefont {Huang}},\ }\bibfield
   {title} {\bibinfo {title} {Universal superreplication of unitary gates},\
  }\href {https://doi.org/10.1103/PhysRevLett.114.120504} {\bibfield  {journal}
  {\bibinfo  {journal} {Phys. Rev. Lett.}\ }\textbf {\bibinfo {volume} {114}},\
  \bibinfo {pages} {120504} (\bibinfo {year} {2015})}\BibitemShut {NoStop}%
\bibitem [{\citenamefont {Hayashi}(2006)}]{hayashi2006su2}%
  \BibitemOpen
  \bibfield  {author} {\bibinfo {author} {\bibfnamefont {M.}~\bibnamefont
  {Hayashi}},\ }\bibfield  {title} {\bibinfo {title} {Parallel treatment of
  estimation of {$\mathrm{SU}(2)$} and phase estimation},\ }\href
  {https://doi.org/10.1016/j.physleta.2006.01.043} {\bibfield  {journal}
  {\bibinfo  {journal} {Phys. Lett. A}\ }\textbf {\bibinfo {volume} {354}},\
  \bibinfo {pages} {183} (\bibinfo {year} {2006})}\BibitemShut {NoStop}%
\bibitem [{\citenamefont {D{\"u}r}\ \emph {et~al.}(2015)\citenamefont
  {D{\"u}r}, \citenamefont {Sekatski},\ and\ \citenamefont
  {Skotiniotis}}]{dur2015superreplication}%
  \BibitemOpen
  \bibfield  {author} {\bibinfo {author} {\bibfnamefont {W.}~\bibnamefont
  {D{\"u}r}}, \bibinfo {author} {\bibfnamefont {P.}~\bibnamefont {Sekatski}},\
  and\ \bibinfo {author} {\bibfnamefont {M.}~\bibnamefont {Skotiniotis}},\
  }\bibfield  {title} {\bibinfo {title} {Deterministic superreplication of
  one-parameter unitary transformations},\ }\href
  {https://doi.org/10.1103/PhysRevLett.114.120503} {\bibfield  {journal}
  {\bibinfo  {journal} {Phys. Rev. Lett.}\ }\textbf {\bibinfo {volume} {114}},\
  \bibinfo {pages} {120503} (\bibinfo {year} {2015})}\BibitemShut {NoStop}%
\bibitem [{\citenamefont {Harrow}(2004)}]{harrow}%
  \BibitemOpen
  \bibfield  {author} {\bibinfo {author} {\bibfnamefont {A.}~\bibnamefont
  {Harrow}},\ }\bibfield  {title} {\bibinfo {title} {Coherent communication of
  classical messages},\ }\href {https://doi.org/10.1103/PhysRevLett.92.097902}
  {\bibfield  {journal} {\bibinfo  {journal} {Phys. Rev. Lett.}\ }\textbf
  {\bibinfo {volume} {92}},\ \bibinfo {pages} {097902} (\bibinfo {year}
  {2004})}\BibitemShut {NoStop}%
\bibitem [{\citenamefont {Yang}\ and\ \citenamefont
  {Wang}()}]{yangwangInPreparation}%
  \BibitemOpen
  \bibfield  {author} {\bibinfo {author} {\bibfnamefont {Y.}~\bibnamefont
  {Yang}}\ and\ \bibinfo {author} {\bibfnamefont {J.}~\bibnamefont {Wang}},\
  }\href@noop {} {}\bibinfo {note} {In preparation}\BibitemShut {NoStop}%
\bibitem [{\citenamefont {Yang}\ and\ \citenamefont
  {Hayashi}(2021)}]{repmatch}%
  \BibitemOpen
  \bibfield  {author} {\bibinfo {author} {\bibfnamefont {Y.}~\bibnamefont
  {Yang}}\ and\ \bibinfo {author} {\bibfnamefont {M.}~\bibnamefont {Hayashi}},\
  }\bibfield  {title} {\bibinfo {title} {Representation matching for remote
  quantum computing},\ }\href {https://doi.org/10.1103/PRXQuantum.2.020327}
  {\bibfield  {journal} {\bibinfo  {journal} {PRX Quantum}\ }\textbf {\bibinfo
  {volume} {2}},\ \bibinfo {pages} {020327} (\bibinfo {year}
  {2021})}\BibitemShut {NoStop}%
\bibitem [{\citenamefont {Bennett}\ and\ \citenamefont
  {Wiesner}(1992)}]{bennett1992dense}%
  \BibitemOpen
  \bibfield  {author} {\bibinfo {author} {\bibfnamefont {C.~H.}\ \bibnamefont
  {Bennett}}\ and\ \bibinfo {author} {\bibfnamefont {S.~J.}\ \bibnamefont
  {Wiesner}},\ }\bibfield  {title} {\bibinfo {title} {Communication via one-
  and two-particle operators on {Einstein-Podolsky-Rosen} states},\ }\href
  {https://doi.org/10.1103/PhysRevLett.69.2881} {\bibfield  {journal} {\bibinfo
   {journal} {Phys. Rev. Lett.}\ }\textbf {\bibinfo {volume} {69}},\ \bibinfo
  {pages} {2881} (\bibinfo {year} {1992})}\BibitemShut {NoStop}%
\bibitem [{\citenamefont {Bergholm}\ \emph {et~al.}(2005)\citenamefont
  {Bergholm}, \citenamefont {Vartiainen}, \citenamefont {M{\"o}tt{\"o}nen},\
  and\ \citenamefont {Salomaa}}]{local-multiplex}%
  \BibitemOpen
  \bibfield  {author} {\bibinfo {author} {\bibfnamefont {V.}~\bibnamefont
  {Bergholm}}, \bibinfo {author} {\bibfnamefont {J.~J.}\ \bibnamefont
  {Vartiainen}}, \bibinfo {author} {\bibfnamefont {M.}~\bibnamefont
  {M{\"o}tt{\"o}nen}},\ and\ \bibinfo {author} {\bibfnamefont {M.~M.}\
  \bibnamefont {Salomaa}},\ }\bibfield  {title} {\bibinfo {title} {Quantum
  circuits with uniformly controlled one-qubit gates},\ }\href
  {https://doi.org/10.1103/PhysRevA.71.052330} {\bibfield  {journal} {\bibinfo
  {journal} {Phys. Rev. A}\ }\textbf {\bibinfo {volume} {71}},\ \bibinfo
  {pages} {052330} (\bibinfo {year} {2005})}\BibitemShut {NoStop}%
\bibitem [{\citenamefont {Shende}\ \emph {et~al.}(2006)\citenamefont {Shende},
  \citenamefont {Bullock},\ and\ \citenamefont {Markov}}]{local-dense}%
  \BibitemOpen
  \bibfield  {author} {\bibinfo {author} {\bibfnamefont {V.~V.}\ \bibnamefont
  {Shende}}, \bibinfo {author} {\bibfnamefont {S.~S.}\ \bibnamefont
  {Bullock}},\ and\ \bibinfo {author} {\bibfnamefont {I.~L.}\ \bibnamefont
  {Markov}},\ }\bibfield  {title} {\bibinfo {title} {Synthesis of quantum-logic
  circuits},\ }\href {https://doi.org/10.1109/TCAD.2005.855930} {\bibfield
  {journal} {\bibinfo  {journal} {IEEE Trans. Comput.-Aided Des. Integr.
  Circuits Syst.}\ }\textbf {\bibinfo {volume} {25}},\ \bibinfo {pages} {1000}
  (\bibinfo {year} {2006})}\BibitemShut {NoStop}%
\end{thebibliography}%

\section*{End Matter} 
\subsection{A no-go for using classical communication only}

\begin{proposition}\label{prop:no-classical-recovery}
Suppose Alice and Bob start in a product state and Bob has at most
$n$ queries to the unknown qubit gate. Every protocol exchanging only
classical messages satisfies $\eta_n\ge 1/4$ in Eq.~\eqref{eq:main-error}
for every $n\ge 1$, regardless of the number of bits sent in either
direction.
\end{proposition}

\begin{proof}
It suffices to consider $U_\theta=e^{-i\theta\sigma_z/2}$ with $\sigma_z=|0\>\<0|-|1\>\<1|$.  
For the GHZ input $(|0\>^{\otimes n}+|1\>^{\otimes n})/\sqrt 2$, the ideal output is
$\ket{\psi_\theta}=(|0\>^{\otimes n}+e^{in\theta}|1\>^{\otimes n})/\sqrt 2$
up to a global phase.

The crucial limitation of a classical-message-only protocol is that the output state is constrained to be of the form $\rho_\theta=\sum_t p_t(\theta)\sigma_t$, where $\sigma_t$ are arbitrary $\theta$-independent quantum states and all phase dependence enters through the probabilities $p_t(\theta)$. This is because the $\theta$-dependence needs to come from Bob in a decohered form. 

Here, $p_t(\theta)$ is a polynomial of $e^{i\theta}$, whose degree is constrained by the query number.
Each query multiplies the off-diagonal blocks of the queried qubit by
$e^{\pm i\theta}$. All other operations on the unnormalized branch
state are $\theta$-independent linear maps. Hence
$p_t(\theta)=\sum_{k=-n}^n c_{t,k}e^{ik\theta}$. Positivity gives
\[
  0\le \frac1n\sum_{j=0}^{n-1}p_t(\theta+2\pi j/n)
  =c_{t,0}+2\operatorname{Re}(c_{t,n}e^{in\theta}).
\]
Minimizing over $\theta$ yields $|c_{t,n}|\le c_{t,0}/2$.

The diagonal populations of $\sigma_t$ on $|0\>^{\otimes n},|1\>^{\otimes n}$ sum to at
most one, and $|\<0|^{\otimes n}\sigma_t|1\>^{\otimes n}|\le 1/2$. Thus
\begin{align*}
  \int_0^{2\pi}\frac{\mathrm d\theta}{2\pi}\,
  \bra{\psi_\theta}\rho_\theta\ket{\psi_\theta}
  &\le \frac12+\frac12\sum_t |c_{t,n}| \\
  &\le \frac12+\frac14\sum_t c_{t,0}=\frac34 .
\end{align*}
For some $\theta$, the projector onto $\ket{\psi_\theta}$ accepts the
ideal output with probability one and the actual output with probability
at most $3/4$. This gives $\eta_n\ge 1/4$.
\end{proof}

\subsection{The coherent round trip} 
Suppose Alice and Bob preshare $\ket\Phi=(\ket{00}+\ket{11})/\sqrt2$.
Using superdense coding~\cite{bennett1992dense} and its coherent inverse~\cite{harrow}, Alice can give Bob coherent control of a unitary with one qubit in each direction.
\begin{lemma}[Coherent round trip for one base-four digit]\label{lem:round}
Let $\{\ket z_A:z=0,1,2,3\}$ be the basis of Alice's digit register, and let $V_z$ be a unitary on Bob's data and work registers that he can select when he holds $z$. With one shared Bell pair $|\Phi\>$, one qubit from Alice to Bob and one qubit back implement
\begin{equation}
 \sum_z\ket z_A\ket{\psi_z}_{BX}\ket\Phi
 \longmapsto
 \sum_z\ket z_A(V_z\otimes I_X)\ket{\psi_z}_{BX}\ket\Phi,
 \label{a:round}
\end{equation}
where $X$ denotes an arbitrary reference register.  
\end{lemma}
\begin{proof}
A digit $z=2a+b$, with $a,b\in\{0,1\}$, selects one of the four Bell codewords
\begin{equation}
 \ket{\Phi_{2a+b}}=(\sigma_x^a\sigma_z^b\otimes I)\ket\Phi,
 \qquad B_\Phi=\sum_{a,b=0}^1\ket{a,b}\bra{\Phi_{2a+b}} .
 \label{a:bell}
\end{equation}
For the digit $z$, Alice applies $\sigma_x^a \sigma_z^b$ to her half of $\ket\Phi$, controlled by the digit she retains, and sends this qubit to Bob. Bob applies $B_\Phi\ket{\Phi_z}=\ket{a,b}$ by Eq.~\eqref{a:bell}. 
With these qubits as controls he performs $V_z$. 
Bob reverses the change of basis and returns Alice's half. Her controlled inverse $\sigma_z^b \sigma_x^a$ restores $\ket\Phi$ for every digit. Linearity gives Eq.~\eqref{a:round} with the pair factored from the data and reference registers.
\end{proof}
 
Alice can likewise use her retained spin label $j$ to erase Bob's copy of any function $f(j)$. The base protocol takes $f(j)=r(j)$, encoded by its rank among the distinct reference spins.

\begin{lemma}[Erasure of an existing copy]\label{lem:erase}
Let $f(j)$ be any label Alice can compute from her retained $j$. Suppose Bob holds a copy in a fixed $\ell$-bit encoding, denoted by $\ket{f(j)}_B$. Sending $\lceil\ell/2\rceil$ qubits from Bob to Alice implements
\begin{equation}
 \sum_j\ket j_A\ket{\psi_j}\ket{f(j)}_B
 \longmapsto
 \left(\sum_j\ket j_A\ket{\psi_j}\right)\ket\Phi^{\otimes\lceil\ell/2\rceil}.
 \label{a:erase}
\end{equation}
\end{lemma}

\onecolumngrid
\clearpage
\appendix
\setcounter{secnumdepth}{2}
\hypersetup{bookmarksdepth=2}
\renewcommand{\thesubsection}{\thesection.\arabic{subsection}}
\makeatletter
\renewcommand{\p@subsection}{}
\makeatother
\numberwithin{equation}{section}
\setlength{\emergencystretch}{1em}
\raggedbottom
\definecolor{appendixlink}{rgb}{0.04,0.27,0.34}
\hypersetup{linkcolor=appendixlink,urlcolor=appendixlink}

\addtocontents{toc}{\protect\fi}

\tableofcontents

\section{Preliminaries}\label{app:B}

The appendices are arranged as follows. Appendix~\ref{app:B} prepares some preliminaries. Appendix~\ref{app:C} uses these embeddings to construct the circuit of Theorem~\ref{thm:result}. Appendices~\ref{app:D}--\ref{app:local-cost} bound its error, count its queries and communication, and count its local gates, respectively. Appendix~\ref{app:optimality} proves the communication lower bounds, and Appendix~\ref{app:proofs} collects the lemma proofs.

\subsection{Spin decomposition and splitting}\label{b:spin-subsection}

The spin decomposition identifies the part of Alice's input on which the unknown gate acts. For $h\in\tfrac12\mathbb Z_{\ge0}$ let $\spc{R}_h=\Sym^{2h}(\mathbb C^2)$ and $D_h(U)=U^{\otimes 2h}|_{\spc{R}_h}$. Writing $|w|$ for the number of ones in a binary string $w$, the Dicke basis of $\spc R_{k/2}$ is
\[
 \ket{k,m}=\binom{k}{m}^{-1/2}
    \sum_{\substack{w\in\{0,1\}^{k}\\ |w|=m}}\ket w ,
 \qquad m=0,\ldots,k .
\] For a unit qubit $\ket v$, the spin-$h$ coherent ket is $\ket v^{\otimes 2h}$. We write $dv$ for the uniform probability measure on qubit rays.

\begin{lemma}[Spin splitting and averaging]\label{lem:spin}
The Schur transform is a known basis change giving
\begin{equation}
 (\mathbb C^2)^{\otimes n}\simeq\bigoplus_{j=0}^N \spc{R}_j\otimes\spc{M}_j,
 \qquad U^{\otimes n}\simeq\bigoplus_{j=0}^N D_j(U)\otimes\Id_{\spc{M}_j}.
 \label{b:schur}
\end{equation}
The multiplicity basis is indexed by $1\le\alpha\le\dim\spc M_j$, where $\dim\spc M_j=\binom{n}{N-j}-\binom{n}{N-j-1}$ for $n=2N$ and $\binom n{-1}=0$. Fix any finite family of nonnegative half-integer spins $j_a$ with $\sum_a j_a=j$. Grouping the $2j$ qubits into sets of sizes $2j_a$ defines an isometry $\Gamma_j:\spc R_j\to\bigotimes_a\spc R_{j_a}$ for this partition, satisfying
\begin{align}
 \Gamma_j\ket v^{\otimes2j}&=\bigotimes_a\ket v^{\otimes2j_a},
 & \Gamma_jD_j(U)&=\Big[\bigotimes_a D_{j_a}(U)\Big]\Gamma_j .
 \label{b:split}
\end{align}
For Haar probability $dg$ on $\grp{SU}(2)$ and any $T:\spc{R}_j\to \spc{R}_j$,
\begin{equation}
 \int (\ket v\bra v)^{\otimes2j}\,dv=\frac{\Id_{\spc{R}_j}}{2j+1},
 \qquad \int D_j(g)^\dagger T D_j(g)\,dg
 =\frac{\Tr T}{2j+1}\Id_{\spc{R}_j}.
 \label{b:resolution}
\end{equation}
\end{lemma}
\prooflater{e:spin}

For a general spin state $\ket\psi\in\spc R_j$, the first identity in Eq.~\eqref{b:resolution} gives the exact superposition
\[
 \ket\psi=(2j+1)\int \ket v^{\otimes 2j}
         \big[(\bra v)^{\otimes 2j}\ket\psi\big]\,dv .
\]
Thus the coherent powers span $\spc R_j$. On this spanning family, Eq.~\eqref{b:split} specifies $\Gamma_j$, and linearity gives $\Gamma_j\ket\psi$ for arbitrary amplitudes. The resulting registers can be entangled. On a Dicke ket the split is
\begin{equation}
 \Gamma_j\ket{2j,m}=
 \sum_{\substack{0\le m_a\le 2j_a\\ \sum_a m_a=m}}
 \sqrt{\frac{\prod_a\binom{2j_a}{m_a}}{\binom{2j}{m}}}
 \bigotimes_a\ket{2j_a,m_a}.
 \label{e:dicke-split}
\end{equation}
The integers $m_a$ count the excitations in the individual registers.

\subsection{Dicke-basis embeddings for nearby spins}\label{b:dicke-subsection}

Given two nearby symmetric-qubit counts $k$ and $k_0$, we embed their Dicke kets in a common pair of registers. The estimate below compares coherent states pointing in the same direction after these embeddings. Write a qubit direction in latitude and azimuth variables $p\in[0,1]$ and $\phi\in[0,2\pi)$. In these coordinates $dv=dp\,d\phi/(2\pi)$, and
\begin{equation}
 \ket{p,\phi;k}
 =\big(\sqrt{1-p}\ket0+e^{i\phi}\sqrt p\ket1\big)^{\otimes k}
 =\sum_{m=0}^k e^{im\phi}\sqrt{P_{k,p}(m)}\ket{k,m},
 \qquad P_{k,p}(m)=\binom{k}{m}p^m(1-p)^{k-m}.
 \label{b:dicke-state}
\end{equation}
Let $k_0,\Delta$ be integer wire counts with $1\le\Delta\le k_0/2$, and let $k$ be an integer with $|k-k_0|\le\Delta$. The band number, its midpoint and the nearest excitation count are
\[
 B=\lceil\sqrt\Delta\rceil,\qquad
 h(x)=\min\{\lfloor Bx\rfloor,B-1\}\quad(0\le x\le1),\qquad
 p_h=(h+\tfrac12)/B,\qquad a_k(h)=\lfloor kp_h+\tfrac12\rfloor .
\]
Thus an internal boundary belongs to the band on its right and $x=1$ belongs to the last band. Encode the band and signed excitation offset in two computational-basis registers by
\begin{equation}
 J_k\ket{k,m}\mathrel{:=}\ket{h}_{\mathrm{band}}\otimes\ket{m-a_k(h)}_{\mathrm{offset}},\qquad h=h(m/k).
 \label{b:dicke-map}
\end{equation}

For known $k$, this encoding is exactly reversible on its image. Every occupied pair $(h,\nu)$ has the unique preimage
\begin{equation}
 J_k^\dagger\bigl(\ket h_{\rm band}\ket\nu_{\rm offset}\bigr)
   =\ket{k,\nu+a_k(h)},\qquad J_k^\dagger J_k=\Id_{\Sym^k(\mathbb C^2)} .
 \label{b:dicke-inverse}
\end{equation}
Indeed, the count $m=\nu+a_k(h)$ recovers both labels by Eq.~\eqref{b:dicke-map}. The inverse acts coherently on every superposition and on inputs entangled with a reference register. In block $i$, Bob uses the received digit and $r(j)$ to select $k=2j_i$ and hence this inverse. The approximation in the following lemma concerns the alignment of two different embeddings $J_k$ and $J_{k_0}$.

\begin{lemma}[Alignment of nearby spins]\label{lem:dicke}
Each map in Eq.~\eqref{b:dicke-map} is an isometry and, for an absolute constant $c$,
\begin{equation}
 \int_0^1dp\int_0^{2\pi}\frac{d\phi}{2\pi}
 \min_{|\zeta|=1}
 \big\|J_k\ket{p,\phi;k}-\zeta J_{k_0}\ket{p,\phi;k_0}\big\|^2
 \le c\sqrt{\frac{\Delta+1}{k_0}}.
 \label{b:alignment}
\end{equation}
For $\Delta=0$ use $J_{k_0}\ket{k_0,m}=\ket{0}_{\rm band}\ket m_{\rm offset}$, including $k_0=m=0$. Then the squared distance is zero.
\end{lemma}
\prooflater{e:dicke}
In Eq.~\eqref{b:alignment}, the error for spin coherent inputs is averaged over the Haar-distributed direction $(p,\phi)$. Individual directions can have larger errors, and the minimizing phase may depend on the direction. The passage from this average to arbitrary inputs is given in Sec.~\ref{d:random}.

\section{Spin-splitting SU(2) gate-compression protocol}\label{app:C}

We give the circuit for $n=2N$. (For odd $n$, run the even protocol on $n-1$ qubits and send the remaining qubit to Bob and back with the data carrier.) Its message sizes and query-wire counts are fixed before Alice receives her input.

\subsection{Encoding the spin in fixed query blocks}\label{c:registers}

Set $t=\ln(n+2)$ and $A=\lceil t^{20}\rceil$. Alice sends the base-four digits starting with the units digit. An active slot $i$ carries spin $(A+z_i)4^i$ for digit $z_i\in\{0,1,2,3\}$, so its largest digit fixes its capacity. The number of fine slots and the block capacities, in pairs of query wires, are
\begin{equation}
 d_{\rm tot}=\left\lfloor\log_4\max\{1,N/A^2\}\right\rfloor,\qquad
 N_i=(A+3)4^i\quad(0\le i<d_{\rm tot}),\qquad N_*=N-\sum_i N_i .
 \label{c:capacities}
\end{equation}
Here and below an unqualified slot sum or product runs over $i=0,\ldots,d_{\rm tot}-1$. Empty sums equal zero and empty products equal one (the identity for operators).
If $d_{\rm tot}>0$, then $\sum_iN_i=(A+3)(4^{d_{\rm tot}}-1)/3\le(A+3)N/(3A^2)\le N/2$ for $A\ge6$. If $d_{\rm tot}=0$, the coarse block has all $2N$ wires.

If Alice leaves the lowest $b$ digits for later, the corresponding truncated spin is $r_b(j)=4^b\lfloor j/4^b\rfloor$. With all digits set to zero, the active slots need $Aw_b$ units of spin, where $w_b=\sum_{i<b}4^i=(4^b-1)/3$. The largest suffix adds $4^b-1$ more. These two constraints determine the depth
\begin{equation}
 d=d(j)=\max\{0\le b\le d_{\rm tot}: Aw_b\le r_b(j),\ r_b(j)+4^b-1\le N\},
 \qquad r(j)=r_d(j).
 \label{c:word}
\end{equation}
Here $d$ counts the active fine slots for this sector, $b$ is an integer and $b=0$ always qualifies. Every spin $j'\in[r(j),r(j)+4^d-1]$ has the same truncations as $j$ at depths $b\ge d$, so Eq.~\eqref{c:word} gives $d(j')=d(j)$ and $r(j')=r(j)$. In particular, Bob can compute $d$ from $r(j)$ alone. The actual spin is

\begin{subequations}
\begin{equation}
 j=\underbrace{r(j)}_{\text{known from the first message}}
       +\sum_{i=0}^{d_{\rm tot}-1}z_i4^i .
 \label{c:digits}
\end{equation}
Every sector uses the same $d_{\rm tot}$ digit round trips and the same $h_{\mathrm{ref}}$ qubits to send the rank of $r(j)$, with
\begin{equation}
 z_i=\left\lfloor\frac{j-r(j)}{4^i}\right\rfloor\bmod 4
       \quad(0\le i<d_{\rm tot}),\qquad
 h_{\mathrm{ref}}=\left\lceil\log_2\#\{r(0),\ldots,r(N)\}\right\rceil .
 \label{c:digit-value}
\end{equation}
\end{subequations}
On the communication link, $\ket{r(j)}$ denotes the $h_{\mathrm{ref}}$-qubit basis ket for the zero-based rank of $r(j)$ in the sorted list of distinct reference spins. Since $j-r(j)=j\bmod 4^d$, the first $d$ digits are exactly the low digits of $j$, and each inactive slot $i\ge d$ has the forced digit $z_i=0$. The count in Sec.~\ref{d:comm} bounds $h_{\mathrm{ref}}$ by $O(\log_2\log_2 n)$.

\medskip

\noindent\textit{How are the spins allocated?}
Write $j_i=j_i(z_i)$ for the spin selected in slot $i$. For every digit that can occur given $r(j)$, the allocation is
\begin{equation}
 j_i(z_i)=j_i(0)+z_i4^i\quad(0\le i<d_{\rm tot}),\qquad j_i(0)=A4^i\quad(i<d).
 \label{c:slot}
\end{equation}
An active slot has $N_i-j_i(z_i)=(3-z_i)4^i$ singlet pairs. The coarse block and the inactive slots must hold the remaining $r(j)-Aw_d$ units of reference spin. By Eq.~\eqref{c:word},
\[
 0\le r(j)-Aw_d\le N-(A+3)w_d=N_*+\sum_{i=d}^{d_{\rm tot}-1}N_i .
\]
Filling the coarse block first and the inactive slots in increasing order gives
\begin{equation}
 j_*=\min\{N_*,r(j)-Aw_d\},\qquad
 j_i(0)=\min\!\left\{N_i,\ r(j)-Aw_d-j_*-\sum_{k=d}^{i-1}j_k(0)\right\}
       \quad(d\le i<d_{\rm tot}).
 \label{c:coarse}
\end{equation}
This exhausts $r(j)-Aw_d$, so $r(j)=j_*+\sum_i j_i(0)$. Adding the digits gives
\begin{equation}
 j=j_*+\sum_i j_i(z_i)=r(j)+\sum_{i<d}z_i4^i,\qquad
 2N_*+\sum_i2N_i=n .
 \label{c:ledger}
\end{equation}
In particular, at $j=N$ Eq.~\eqref{c:ledger} forces every block to carry its maximum spin.

\medskip

\noindent\textit{How much can a slot spin vary?}
At each active position,
\begin{equation}
 j_i(0)=A4^i,\qquad 0\le j_i(z_i)-j_i(0)=z_i4^i\le (3/A)j_i(0).
 \label{c:localbounds}
\end{equation}
In an inactive slot $z_i=0$, so the spin stays at $j_i(0)$.

\subsection{One data register for the compatible spins}\label{b:encode-subsection}

For every sector, Eqs.~\eqref{c:slot}--\eqref{c:ledger} determine a splitting $j=j_*+\sum_i j_i$. Before the digits arrive, Bob knows $r(j)=j_*+\sum_i j_i(0)$ and all its summands. We now construct the carrier Alice can send for all sectors with this reference spin, using Lemma~\ref{lem:dicke} and the variation bound in Eq.~\eqref{c:localbounds}.

The same local data registers suffice for all reference spins. Take
\[
 \spc H_*=\operatorname{span}\{\ket m:0\le m\le2N_*\},\qquad
 \spc H_i=\operatorname{span}\{\ket h\ket\nu:0\le h\le2N_i,\;-2N_i\le\nu\le2N_i\}.
\]

Each basis label is an integer. The coarse embedding $J_{*,2j_*}\ket{2j_*,m}=\ket m_*$ identifies $\spc R_{j_*}$ with its image in $\spc H_*$. For an active slot use Eq.~\eqref{b:dicke-map} with
\[
 k=2j_i(z_i),\qquad k_0=2j_i(0),\qquad
 \Delta=\max_{z\in\{0,1,2,3\}}2|j_i(z)-j_i(0)|.
\]
In an active slot $0\le h<B=\lceil\sqrt\Delta\rceil$, with $\Delta\le2N_i$, and $|m-a_{2j_i}(h)|\le2j_i\le2N_i$. For an inactive slot use the $\Delta=0$ encoding of Lemma~\ref{lem:dicke}. In an active slot Eq.~\eqref{c:localbounds} gives $\Delta/k_0\le3/A\le1/2$ and $k_0\ge 2A$. Thus each family of embeddings is fixed by $r(j)$. Within this family the indices $i$ and $2j_i$ specify the embedding. The ideal placement of $\spc R_j$ in Bob's full data space is
\begin{subequations}
\begin{equation}
 W_j=\Big(J_{*,2j_*}\otimes\bigotimes_i J_{i,2j_i}\Big)\Gamma_j:
 \spc{R}_j\longrightarrow \spc H_*\otimes\bigotimes_i\spc{H}_i .
 \label{b:W}
\end{equation}
Setting every fine digit to zero in Eq.~\eqref{b:W} gives $W_{r(j)}=(J_{*,2j_*}\otimes\bigotimes_i J_{i,2j_i(0)})\Gamma_{r(j)}$. Choose a subspace containing the image of the full reference spin space,
\begin{equation}
 W_{r(j)}(\spc R_{r(j)})\ \subseteq\ \spc S_{r(j)}\ \subseteq\ \spc H_*\otimes\bigotimes_i\spc H_i ,
 \qquad \dim\spc S_{r(j)}=n+1 .
 \label{b:carrier}
\end{equation}
Such a subspace exists since $\dim W_{r(j)}(\spc R_{r(j)})=2r(j)+1\le n+1$ and the ambient dimension is at least $(2N_*+1)\prod_i(2N_i+1)\ge1+2N_*+\sum_i2N_i=n+1$.

The carrier register $\carr$ has space $\spc H_{\carr}$ with basis $\{\ket y_{\carr}:0\le y\le n\}$ and fits in $\lceil\log_2(n+1)\rceil$ qubits. To define Bob's unpacking isometry $I_{r(j)}:\spc H_{\carr}\to\spc S_{r(j)}$, map its first $2r(j)+1$ basis vectors to the reference Dicke basis and complete to an orthonormal basis of $\spc S_{r(j)}$. This gives
\begin{equation}
 I_{r(j)}\ket m_{\carr}=W_{r(j)}\ket{2r(j),m}\quad(0\le m\le2r(j)),\qquad
 I_{r(j)}^\dagger I_{r(j)}=\Id_{\carr},\qquad P_{r(j)}=I_{r(j)}I_{r(j)}^\dagger .
 \label{b:unpack}
\end{equation}
\end{subequations}
Here $P_{r(j)}$ projects onto $\spc S_{r(j)}$. Alice and Bob fix each completion in advance.

\medskip
\noindent\textit{Remark on unpacking the ideal placement.}
Knowing $j$ would let Bob unpack exactly by $\ket m_{\carr}\mapsto W_j\ket{2j,m}$. When the carrier arrives he has only $r(j)$. He must apply the same $I_{r(j)}$ to all sectors with this reference spin. If Alice used $I_{r(j)}^\dagger W_j$ for packing, Bob would obtain
\[
 I_{r(j)} I_{r(j)}^\dagger W_j\ket\psi=P_{r(j)}W_j\ket\psi .
\]
This recovers every ideal placement precisely when $W_j(\spc R_j)\subseteq\spc S_{r(j)}$ for all those sectors. For $j=r(j)$, this inclusion follows from Eq.~\eqref{b:carrier}. For the other sectors the component outside $\spc S_{r(j)}$ would be lost. The following lemma constructs a physical isometry $F_j$ into the same subspace.

\begin{lemma}[Physical data encoding]\label{lem:encode}
For each spin $j$ with reference spin $r(j)$, let $F_j:\spc{R}_j\to \spc{S}_{r(j)}$ be the isometric polar factor of $P_{r(j)}W_j$, completed on its kernel, so that
\begin{equation}
 P_{r(j)}W_j=F_j\sqrt{W_j^\dagger P_{r(j)}W_j}.
 \label{b:polar}
\end{equation}
Alice sends $I_{r(j)}^\dagger F_j\ket\psi\in\spc H_{\carr}$. Since $P_{r(j)}F_j=F_j$ and $F_j^\dagger F_j=\Id_{\spc R_j}$, the sending map is isometric and Bob recovers $I_{r(j)}(I_{r(j)}^\dagger F_j\ket\psi)=F_j\ket\psi$ exactly. For an absolute constant $c$, its discrepancy from the ideal placement satisfies
\begin{equation}
 E_j=(F_j-W_j)^\dagger(F_j-W_j),\qquad
 0\le E_j\le4\Id_{\spc{R}_j},\qquad
 \frac{\Tr E_j}{2j+1}\le c d_{\mathrm{tot}} A^{-1/2}.
 \label{b:encoding-error}
\end{equation}
\end{lemma}
\prooflater{e:encode}

\medskip
\noindent\textit{Where do the two encodings agree?}
Both maps have domain $\spc R_j$. For each $\ket\psi\in\spc R_j$,
\[
 F_j\ket\psi=W_j\ket\psi
 \quad\Longleftrightarrow\quad W_j\ket\psi\in\spc S_{r(j)} .
\]
The forward implication follows from $\operatorname{ran}F_j\subseteq\spc S_{r(j)}$, where $\operatorname{ran}F_j$ denotes the range of $F_j$. Conversely, if $P_{r(j)}W_j\ket\psi=W_j\ket\psi$, then $W_j^\dagger P_{r(j)}W_j\ket\psi=\ket\psi$, and Eq.~\eqref{b:polar} gives the equality. Hence $\operatorname{ran}F_j\cap\operatorname{ran}W_j=\spc S_{r(j)}\cap\operatorname{ran}W_j$. In particular, $F_{r(j)}=W_{r(j)}$ on all of $\spc R_{r(j)}$ by Eq.~\eqref{b:carrier}.

\subsection{Circuit for a selected spin on fixed query wires}\label{b:load-subsection}

We now implement each selected spin with the fixed number of wires allocated in Eq.~\eqref{c:capacities}. Fix a reference value $r(j)$ and a block $i$, where $i=*$ includes the coarse block. Bob stores the embedded state in the data register $\spc H_i$. The separate query register $Q_i$ has space $\spc H_{Q_i}=(\mathbb C^2)^{\otimes 2N_i}$ and starts in $\ket{0}_{Q_i}=\ket{0}^{\otimes 2N_i}$. For the coarse block the only selected spin is $\ell=j_*$. For a fine slot the allowed spins are $\ell=j_i(z_i)$ for digits compatible with $r(j)$, as in Eqs.~\eqref{c:slot} and~\eqref{c:coarse}. In either case $0\le\ell\le N_i$, and the embedding $J_{i,2\ell}:\spc R_\ell\to\spc H_i$ is the one used in Eq.~\eqref{b:W}. Write $\ket\omega=(\ket{01}-\ket{10})/\sqrt2$ for the qubit singlet.

\begin{lemma}[Spin selection on fixed wires]\label{lem:load}
There is a known unitary $L_{i,\ell}$ on the data and query registers satisfying
\begin{equation}
 L_{i,\ell}\big(J_{i,2\ell}\ket\psi\otimes\ket{0}_{Q_i}\big)
  =\ket{0}_{\spc H_i}\otimes\ket\psi\otimes\ket\omega^{\otimes(N_i-\ell)},
 \qquad \ket\psi\in \spc R_\ell .
 \label{b:loader}
\end{equation}
The first $2\ell$ query wires carry $\ket\psi$. Applying $U$ to all $2N_i$ wires and undoing the loader gives
\begin{equation}
 L_{i,\ell}^\dagger(\Id_{\spc H_i}\otimes U^{\otimes 2N_i})L_{i,\ell}
    \big(J_{i,2\ell}\ket\psi\otimes\ket0_{Q_i}\big)
  =J_{i,2\ell}D_\ell(U)\ket\psi\otimes\ket0_{Q_i}.
 \label{b:load-action}
\end{equation}
On the allowed control subspace the controlled loader is $\sum_\ell\ket\ell\bra\ell\otimes L_{i,\ell}$. Each $L_{i,\ell}$ is a unitary on $\spc H_i\otimes\spc H_{Q_i}$, including the orthogonal complement of the prescribed input subspace in Eq.~\eqref{b:loader}. The adjoint uses the same spin control after the queries.
\end{lemma}
\prooflater{e:load}

\medskip{What Bob uses $z_i$ for.}
Using $r(j)$, Bob adds $z_i4^i$ to the reference slot spin in Eq.~\eqref{c:slot} and uses the resulting $j_i$ for both loading and unloading. With a fixed ordering of the $2N_i$ query wires, Eq.~\eqref{b:loader} on the selected subspace reads
\[
 J_{i,2j_i}\ket{2j_i,m}\otimes\ket{0}_{Q_i}
 \ \xrightarrow{\ L_{i,j_i}\ }\
 \ket{0}_{\spc H_i}\otimes
 \underbrace{\ket{2j_i,m}}_{\text{first }2j_i\text{ wires}}\otimes
 \underbrace{\ket\omega^{\otimes(N_i-j_i)}}_{\text{remaining }2(N_i-j_i)\text{ wires}} .
\]
The slot data supply $m$ coherently. In the band and offset basis of Eq.~\eqref{b:dicke-map}, a band and offset $(h,\nu)$ represent $m=\nu+a_{2j_i}(h)$ on this subspace. Thus selecting $j_i$ also tells the loader how to interpret the slot register. Linearity transfers any superposition of Dicke kets, including one entangled with other slots. Bob queries $U$ on all $2N_i$ wires and uses the same $j_i$ to unload them. If the physical placement $F_j\ket\psi$ has a component outside the selected subspace, Bob applies the same full unitary to that component.

\subsection{Execution in chronological order}\label{c:circuit}

The circuit in Fig.~\ref{c:fig} traces the data carrier and digit controls through the base protocol. The steps below include the seed randomization. Every control computed from $j$ acts coherently.

\begin{enumerate}
\item \textbf{Distribute the seed and the control pair.}\label{step:seed}
Alice and Bob fix in advance a list of known gates $g_1,\ldots,g_L$. The construction in Sec.~\ref{a:sampling} gives a list of size $L=O(t^{13})$ that makes the error uniform over input states. Alice prepares $L^{-1/2}\sum_{a=1}^L\ket a_A\ket a_B$ and sends the seed register $B$ to Bob. If $d_{\mathrm{tot}}>0$, Alice also prepares $\ket\Phi_{e_Ae_B}$ and sends one half to Bob. On seed $a$, Alice applies $g_a^{\otimes n}$ to the input. On each query wire, Bob applies the known gate $g_a^{-1}$, queries $U$ once, and applies the known gate $g_a$. The three gates compose to $g_a U g_a^{-1}$.

\item \textbf{Send the reference-spin rank and the carrier register.}
Alice applies the Schur transform and sends Bob the reference-spin rank and the carrier register. On the sector with spin $j$ and reference spin $r(j)$, the sending map acts on the Schur basis as
\begin{equation}
 \ket{j,m,\alpha}_A\longmapsto
 \ket{j,\alpha}_A\otimes\ket{r(j)}_B
       \otimes\big(I_{r(j)}^\dagger F_j\ket{2j,m}\big)_{\carr} .
 \label{c:send}
\end{equation}
Alice retains $j$ and $\alpha$. The sending map is isometric on the irrep register by Lemma~\ref{lem:encode}. Bob uses $r(j)$ to select $I_{r(j)}$ and expands the carrier to obtain $F_j\ket{2j,m}$ across his data registers.

\item \textbf{Run the coarse block.}
Bob obtains $j_*$ from $r(j)$ by Eq.~\eqref{c:coarse}. He applies the loader of Lemma~\ref{lem:load}, queries $U$ on the $2N_*$ wires in parallel and applies the inverse loader. On the spin-$j_*$ subspace this implements $D_{j_*}(g_a U g_a^{-1})$ on seed $a$ by Eq.~\eqref{b:load-action}.

\item \textbf{Send, use and erase the digit $z_i$.}\label{step:digit}
For $i=0,\ldots,d_{\mathrm{tot}}-1$ in this order, Alice computes $z_i$ reversibly from $j$, prepares $\ket{\Phi_{z_i}}$ by the Pauli operation on her half in Eq.~\eqref{a:bell}, and sends that qubit. Bob decodes the Bell pair and uses $r(j)$ and $z_i$ to load spin $j_i(z_i)$ into the $2N_i$ query wires. He applies the seed-conjugated gate $g_aUg_a^{-1}$ to all these wires in parallel, undoes the loader and the Bell decoding, and returns Alice's qubit. Alice undoes her Pauli operation and uncomputes $z_i$. Lemma~\ref{lem:round} restores the pair for arbitrary joint data and work, including superpositions of digits. When $i\ge d$, Alice sends the digit zero and the slot retains the spin specified by $r(j)$ in Eq.~\eqref{c:coarse}. The query-block lengths are
\begin{equation}
 2N_*,\quad 2N_0,\quad 2N_1,\quad\ldots,\quad 2N_{d_{\mathrm{tot}}-1},
 \label{c:schedule}
\end{equation}
with just the coarse block when $d_{\mathrm{tot}}=0$.

\item \textbf{Return the carrier and erase the reference label.}
Controlled on $r(j)$, Bob repacks the data into the $(n+1)$-dimensional carrier and his local repacking register $B_{\rm pack}$. On the data space its action is
\[
 I_{r(j)}\ket y\longmapsto\ket y_{\carr}\ket0_{B_{\rm pack}}\quad(0\le y\le n),
 \qquad \spc S_{r(j)}^\perp\longmapsto\ket0_{\carr}\otimes(\operatorname{span}\{\ket0_{B_{\rm pack}}\})^\perp.
\]
Choose any isometric embedding on the second subspace, with enough work dimensions. Bob keeps all query wires and work at his laboratory and sends the carrier. He also applies Lemma~\ref{lem:erase} to his $h_{\mathrm{ref}}$-qubit register holding $\ket{r(j)}$, sending $\lceil h_{\mathrm{ref}}/2\rceil$ qubits to Alice. She computes $r(j)$ from her retained $j$ to complete the erasure. The resulting Bell pairs are in a common state on all branches. The two return registers can travel in one message.

\item \textbf{Decode and output.}
Controlled on $j$, Alice decodes the range of the sending map using her local decoding register $A_{\rm dec}$,
\[
 I_{r(j)}^\dagger F_j\ket{\psi}\longmapsto\ket{\psi}_{\spc R_j}\ket0_{A_{\rm dec}}
 \qquad(\ket\psi\in\spc R_j).
\]
She maps the orthogonal complement isometrically into $\spc R_j\otimes(\operatorname{span}\{\ket0_{A_{\rm dec}}\})^\perp$. Alice inverts the Schur transform and applies $(g_a^{-1})^{\otimes n}$. The $n$ output qubits are at Alice. All auxiliary registers may now be discarded.
\end{enumerate}

\medskip
\noindent\textit{Action on a fixed spin.}
Fix $j$ and use $i=*,0,\ldots,d_{\rm tot}-1$ to include the coarse block in the product. The spin in each block is specified by Eqs.~\eqref{c:slot} and~\eqref{c:coarse}. With the known unitary loader $L_{i,j_i}$ of Lemma~\ref{lem:load}, the block operator and their product for the base protocol are
\begin{align}
 B_{i,j}(U)&=L_{i,j_i}^\dagger
        (\Id_{\spc H_i}\otimes U^{\otimes2N_i})L_{i,j_i},\nonumber\\
 T_j(U)&=B_{d_{\mathrm{tot}}-1,j}(U)\cdots B_{0,j}(U)B_{*,j}(U).
 \label{c:branch}
\end{align}
Each loader acts unitarily even off its selected spin subspace. On seed $a$, the conjugations on the query wires give $T_j(g_a U g_a^{-1})$. Each operator acts as the identity on all other factors. For $d_{\mathrm{tot}}=0$ the product of digit operators is the identity. On the ideal input $W_j\ket\psi$, every data factor is in its selected subspace. The block action in Eq.~\eqref{b:load-action} resets each wire register to zero, and the spin-splitting identity in Eq.~\eqref{b:split} gives
\begin{equation}
 T_j(U)\big(W_j\ket\psi\otimes\ket0\big)
       =W_j D_j(U)\ket\psi\otimes\ket0 .
 \label{c:exact}
\end{equation}
Here $\ket0=\ket0_{Q_*}\otimes\bigotimes_i\ket0_{Q_i}$. The physical input is $F_j\ket\psi\otimes\ket0$. On this input the query work can remain entangled with the data. In Eq.~\eqref{d:endpoints}, we retain this work when comparing the output with the desired physical placement $F_jD_j(U)\ket\psi\otimes\ket0$. The Bell-pair restoration in step~\ref{step:digit} holds on both inputs.

\subsection{Worked example for two spin sectors}\label{c:worked-runs}

Follow Fig.~\ref{c:fig} on the one-excitation input $\ket{2j,1}$, for $j=635$ or $805$. Take $n=2880$, $N=1440$ and $A=6$ to make the two digit blocks visible. The asymptotic error estimate uses the choice $A=\lceil t^{20}\rceil$ specified with Eq.~\eqref{c:capacities}. All operations below are coherent on a superposition of the two spins.

\medskip
\noindent\textit{1. Compute the reference spin and allocate the blocks.}
There are $d_{\rm tot}=2$ digit slots, with capacities $(N_*,N_0,N_1)=(1395,9,36)$. Leaving both digits unresolved requires $30\le r_2(j)\le1425$. The two reference spins satisfy this condition, giving
\[
 635=\underbrace{39\cdot16}_{r(635)=624}+3+2\cdot4,\qquad
 805=\underbrace{50\cdot16}_{r(805)=800}+1+1\cdot4 .
\]
The two active slots reserve $6$ and $24$ units of spin when their digits are zero. Bob thus loads $j_*=r(j)-30$ in the coarse block. Adding the place-weighted contributions of the low digits of $j$ gives
\[
\begin{array}{c@{\qquad}c@{\qquad}c@{\qquad}c@{\qquad}c}
 j & r(j) & (z_0,z_1) & (j_*,j_0(0),j_1(0)) & (j_*,j_0(z_0),j_1(z_1))\\
 635 &624&(3,2)&(594,6,24)&(594,9,32)\\
 805 &800&(1,1)&(770,6,24)&(770,7,28)
\end{array}
\]
For $j=1430$ the rule gives $r(1430)=1424$ and $j-r(j)=6$, so Alice sends $(2,1)$. The second slot carries spin $28$ and uses all $72$ of its query wires. At the endpoint $j=1440$, the reference spin is $r(1440)=1440$, so $j-r(j)=0$ and both digit messages carry zero. Filling the coarse block and then the two inactive slots gives $(1395,9,36)$. Every query wire then carries symmetric data, including the wires in the two slots receiving zero.

\medskip
\noindent\textit{2. Send and unpack the encoded state of the irrep register.}
After the Schur transform Alice keeps $j$ and its multiplicity register. She sends the index of $r(j)$, one Bell half, and the carrier in $I_{r(j)}^\dagger F_j\ket{2j,1}$. This carrier has dimension $2881$ and fits in 12 qubits. Bob applies $I_{r(j)}$, obtaining $F_j\ket{2j,1}$ before receiving either digit. Its carrier subspace $\spc S_{r(j)}$ is chosen using $W_{624}$ or $W_{800}$, respectively.

For comparison, write $\ket{m_*,m_0,m_1}$ for the product of Dicke kets in the three blocks with their actual spins. The ideal splitting places the excitation in each block with probability proportional to that block's number of symmetric wires, so
\[
 \Gamma_j\ket{2j,1}=
 \sqrt{\frac{j_*}{j}}\ket{1,0,0}
 +\sqrt{\frac{j_0}{j}}\ket{0,1,0}
 +\sqrt{\frac{j_1}{j}}\ket{0,0,1}.
\]
For example, the three probabilities for $j=805$ are $(770,7,28)/805$. Encoding the two fine factors with their Dicke-basis isometries gives the ideal placement $W_j\ket{2j,1}$.

\medskip
\noindent\textit{3. Query the coarse block and the two digit slots.}
Bob runs the coarse query block as soon as the carrier and reference label arrive. The selected subspace of each block uses the wire counts in the table below.
\begin{center}
\begin{tabular}{@{}lrrr@{\qquad}rr@{}}
\toprule
 & & \multicolumn{2}{c}{$j=635$} & \multicolumn{2}{c}{$j=805$}\\
\cmidrule(lr){3-4}\cmidrule(l){5-6}
Block & Queries & Symmetric wires & Singlet pairs & Symmetric wires & Singlet pairs\\
\midrule
Coarse &2790&1188&801&1540&625\\
Digit block 0 &18&18&0&14&2\\
Digit block 1 &72&64&4&56&8\\
\midrule
Total &2880&1270&805&1610&635\\
\bottomrule
\end{tabular}
\end{center}
For $j=635$, Alice encodes digits $3,2$ by applying $\sigma_x\sigma_z$ for the first digit block and $\sigma_x$ for the second. For $j=805$, both digits are $1$ and she applies $\sigma_z$ in each digit block. Each time, Bob decodes the Bell pair, loads the selected spin, queries $U$ on all the wires in that slot and reverses the loader and Bell decoding. He returns Alice's half and she undoes her Pauli operation, restoring the pair. On the ideal placement, Eq.~\eqref{c:exact} gives $D_j(U)$ using $2790+18+72=2880$ queries in either sector.

\medskip
\noindent\textit{4. Return, erase and decode.}
Bob repacks and returns the carrier with the qubits for erasure of $r(j)$. Alice erases the reference label using her retained $j$, decodes the carrier and inverts the Schur transform. The target state of the irrep register is $D_j(U)\ket{2j,1}$. The discrepancies at the two endpoints come from using $F_j$ for the input and output encodings.

Over all $j=0,\ldots,1440$, there are $9$, $6$ and $88$ distinct reference spins at depths $0$, $1$ and $2$, respectively. Thus $h_{\mathrm{ref}}=\lceil\log_2 103\rceil=7$. The first message costs $12+7+1=20$ qubits, the two round trips cost four, and the return costs $12+\lceil7/2\rceil=16$. The base protocol sends 40 qubits in total. The seed adds $\lceil\log_2 L\rceil$ qubits to the first message.

\section{Error of the protocol}\label{app:D}
The circuit in Sec.~\ref{c:circuit} implements the desired spin action exactly on the ideal placement $W_j$. Replacing $W_j$ by the physical placement $F_j$ changes the states at the input and output of the queries. We first bound these two errors in each spin sector, then choose a single finite list of gates that bounds them uniformly on arbitrary inputs.

\subsection{The two encoding errors}\label{d:base}
Fix $j$ and consider the base protocol for any $U\in\grp{SU}(2)$. For any $\ket\xi$ in $\spc R_j\otimes\spc H_X$, the vectors just before Bob repacks the data are $T_j(U)(F_j\ket\xi\otimes\ket0)$ in the protocol and $F_j D_j(U)\ket\xi\otimes\ket0$ for the desired action. Identities on the reference register are implicit. Insert $T_j(U)(W_j\ket\xi\otimes\ket0)=W_jD_j(U)\ket\xi\otimes\ket0$ from Eq.~\eqref{c:exact}. Their difference is exactly
\begin{align}
 &T_j(U)(F_j\ket\xi\otimes\ket0)-F_jD_j(U)\ket\xi\otimes\ket0\nonumber\\
 &\hspace{1em}=\underbrace{T_j(U)\big((F_j-W_j)\ket\xi\otimes\ket0\big)}_{\text{error at input}}
   +\underbrace{(W_j-F_j)D_j(U)\ket\xi\otimes\ket0}_{\text{error at output}} .
 \label{d:endpoints}
\end{align}
The full unitary $T_j(U)$ preserves the norm of the first term's input, even if a slot lies outside the range of its prescribed loader. With $E_j$ from Eq.~\eqref{b:encoding-error}, Eq.~\eqref{d:endpoints} therefore gives
\[
 \|\text{error at input}\|^2=\bra\xi(E_j\otimes I_X)\ket\xi,\qquad
 \|\text{error at output}\|^2=\bra\xi(D_j(U)^\dagger E_jD_j(U)\otimes I_X)\ket\xi .
\]
On the maximally mixed state of the irrep register these expectations coincide. The capacities in Eq.~\eqref{c:capacities} give $d_{\mathrm{tot}}=O(t)$ and $A^{-1/2}\le t^{-10}$. Lemma~\ref{lem:encode} and the slot estimate in Eq.~\eqref{c:localbounds} therefore give
\begin{equation}
 \frac{\Tr E_j}{2j+1}\le c d_{\mathrm{tot}} A^{-1/2}\le c' t^{-9}.
 \label{d:base-bound}
\end{equation}
By Eq.~\eqref{b:resolution}, the normalized trace in Eq.~\eqref{d:base-bound} is the Haar average of the squared discrepancy on spin coherent inputs. The seed average in Sec.~\ref{d:random} gives the uniform bound for arbitrary inputs, including inputs entangled with a reference register. The digit round trips are exact even on the physical placement. The number of digit steps enters the estimate only through the construction of $F_j$ in Eq.~\eqref{b:encoding-error}.

\subsection{Choosing a finite list of gates}\label{a:sampling}
The trace estimate in Eq.~\eqref{d:base-bound} bounds the error in each maximally mixed spin state. To obtain one list of gates for all sectors, we sample the conjugated error operator on the direct sum of their irrep registers. For $n=2N$ this space has dimension
\begin{equation}
 R_n=\sum_{j=0}^N(2j+1)=(N+1)^2 .
 \label{d:parameters}
\end{equation}
The following estimate requires independence between sampled gates. Within a sample, every spin block uses the same gate.

\begin{lemma}[Matrix sampling]\label{lem:sample}
Let $Y_1,\ldots,Y_L$ be independent mean-zero Hermitian matrices on a finite-dimensional space $\spc H$, with $\|Y_a\|_{\rm op}\le M$. If $1\le p\le L$ is an integer and $\delta>0$, then
\begin{equation}
 \Pr\!\left\{\left\|L^{-1}\sum_aY_a\right\|_{\rm op}\ge\delta\right\}
 \le (\dim\spc H)\left(\frac{2e p M^2}{L\delta^2}\right)^p .
 \label{a:sample}
\end{equation}
\end{lemma}
\prooflater{e:sample}

On this direct sum put $D(g)=\bigoplus_jD_j(g)$, $E=\bigoplus_j E_j$ and $\bar E=\int D(g)^\dagger ED(g)\,dg$. Combining Eqs.~\eqref{b:resolution} and~\eqref{d:base-bound} gives $\bar E=\bigoplus_{j=0}^N [(\Tr E_j)/(2j+1)]\Id_{\spc R_j}\preceq c't^{-9}\Id$. To exhibit a finite admissible list choose
\begin{equation}
 \delta=t^{-6},\qquad p=\lceil\ln(2R_n)\rceil,\qquad
 L=\lceil1024p\,\delta^{-2}\rceil.
 \label{d:list}
\end{equation}
For independent Haar samples $g_a$ the matrices $Y_a=D(g_a)^\dagger E D(g_a)-\bar E$ are centered and satisfy $-4I\preceq Y_a\preceq4I$ by Eq.~\eqref{b:encoding-error}. Lemma~\ref{lem:sample} bounds the failure probability at $\delta$ by $R_n(32ep/(L\delta^2))^p<1$. Thus one fixed list obeys
\begin{equation}
  \frac1L\sum_{a=1}^L D(g_a)^\dagger E D(g_a)
      \preceq (c' t^{-9}+t^{-6}) I .
 \label{d:twirl}
\end{equation}
Since $p=O(t)$, Eq.~\eqref{d:list} gives $L=O(t^{13})$. The list depends only on the known $E_j$. If a prescribed selection rule is desired, the strict bound on the failure probability gives a tuple with operator-norm error strictly below $\delta$. For any fixed enumeration of a countable dense subset of $\grp{SU}(2)^L$, continuity permits choosing the first tuple with $\|L^{-1}\sum_aD(g_a)^\dagger E D(g_a)-\bar E\|_{\rm op}<\delta$.

\subsection{Uniform diamond norm error of the randomized circuit}\label{d:random}
Write $\mathcal P_U^{\rm base}$ for the channel of the base protocol in Fig.~\ref{c:fig} and $\Ad(V)(T)=VTV^\dagger$ for the channel induced by an isometry $V$. Tracing out the orthogonal seed labels gives the physical channel
\[
 \mathcal P_U=\frac1L\sum_{a=1}^L
 \Ad\big((g_a^{-1})^{\otimes n}\big)\circ\mathcal P^{\rm base}_{g_aUg_a^{-1}}
 \circ\Ad\big(g_a^{\otimes n}\big).
\]
Take the list of gates from Eq.~\eqref{d:twirl}. It controls both encoding errors for every input, including a coherent superposition of spin sectors.

\begin{proposition}[Randomized protocol]\label{prop:random}
There is a list of $L=O(t^{13})$ gates, depending only on $n$ and the fixed encoding, for which the protocol in Sec.~\ref{c:circuit} has $\eta_n=O(t^{-3})$.
\end{proposition}
\begin{proof}
\textbf{Both endpoints for one seed.} On seed $a$, apply Eq.~\eqref{d:endpoints} to $T_j(g_a U g_a^{-1})$ with input $D_j(g_a)\ket\xi$. The representation law gives $D_j(g_a U g_a^{-1})D_j(g_a)=D_j(g_a)D_j(U)$. The two squared norms are the expectations in the original $\ket\xi$ of
\begin{equation}
 D_j(g_a)^\dagger E_j D_j(g_a),
 \qquad
 D_j(U)^\dagger D_j(g_a)^\dagger E_j D_j(g_a)D_j(U).
 \label{d:two-operators}
\end{equation}
The restriction of Eq.~\eqref{d:twirl} to $\spc{R}_j$ bounds the first averaged operator. Conjugating that inequality by $D_j(U)$ bounds the second for the same seed list and every $U$. Tensoring either inequality with the identity on a multiplicity register and an arbitrary reference register preserves it.

\textbf{Coherence and the channel bound.} In the Schur basis write $\ket\xi=\bigoplus_{j=0}^N\ket{\xi_j}$, where $\ket{\xi_j}\in\spc R_j\otimes\spc M_j\otimes\spc H_X$ and $\sum_j\|\xi_j\|^2=1$. Alice retains the orthogonal labels $j$, so the squared norms for either error term sum across $j$ before the final Schur inverse. The purified seed in step~\ref{step:seed} of Sec.~\ref{c:circuit} has orthogonal labels $a$, so these squared norms are averaged over $a$. Each of the two resulting vectors has squared norm at most $(c't^{-9}+t^{-6})\sum_j\|\xi_j\|^2$. On the ideal term Bob's repacking, Alice's inverse encoding and the final $g_a^{-1}$ decode the input to $U^{\otimes n}\ket\xi$ with the same joint final work state for every input and every $U$. The ideal dilation gives
\[
 \mathsf S_{\rm id}\ket\xi
 =U^{\otimes n}\ket\xi\otimes
 \left(\frac{1}{\sqrt L}\sum_{a=1}^L\ket a_A\ket a_B\right)
 \otimes\ket\Phi^{\otimes(\mathbf 1_{\{d_{\rm tot}>0\}}+\lceil h_{\mathrm{ref}}/2\rceil)}
 \otimes\ket0_{\rm rest}.
\]
Here $\ket0_{\rm rest}$ collects the remaining work registers, including Bob's query wires, $B_{\rm pack}$ and $A_{\rm dec}$. Together with the seed registers and Bell pairs displayed above, these constitute the joint final work register. The physical dilation $\mathsf S_{\rm ph}$ retains the same registers. The triangle inequality gives
\begin{equation}
 \|\mathsf S_{\rm ph}-\mathsf S_{\rm id}\|_{\rm op}
 \le2\sqrt{c't^{-9}+t^{-6}}.
 \label{d:dilation}
\end{equation}
For any test operator $T$, expand $\mathsf S_{\rm ph}T\mathsf S_{\rm ph}^\dagger-\mathsf S_{\rm id}T\mathsf S_{\rm id}^\dagger$ into two terms containing $\mathsf S_{\rm ph}-\mathsf S_{\rm id}$. Their total trace norm is at most $2\|\mathsf S_{\rm ph}-\mathsf S_{\rm id}\|_{\rm op}\|T\|_1$. Tensoring with the identity on a reference register leaves the operator norm unchanged, and discarding work contracts the trace norm. Taking the supremum over $\|T\|_1=1$ on the input and the $2^n$-dimensional reference $X$ and applying the factor $1/2$ in Eq.~\eqref{eq:main-error} gives $\eta_n\le\|\mathsf S_{\rm ph}-\mathsf S_{\rm id}\|_{\rm op}$. The stated bound now follows from Eq.~\eqref{d:dilation}.
\end{proof}

\section{Resources of the protocol}\label{app:resources}\label{app:E}
For the circuit in Sec.~\ref{c:circuit}, the block capacities fix the query schedule and the message dimensions fix the total communication. We count both for $n=2N$, then extend the bounds to odd $n$.

\subsection{Query blocks and messages}\label{d:queries}

The schedule in Eq.~\eqref{c:schedule} fixes the wires in every query block, including those for inactive fine slots. Bob makes one query to $U$ on each wire on every spin and seed branch. The known loader, its inverse and the seed conjugations surround these queries. Summing the wire counts in Eq.~\eqref{c:ledger} gives
\begin{equation}
 2N_*+\sum_{i=0}^{d_{\mathrm{tot}}-1}2N_i=n,\qquad
 \text{number of query blocks}=1+d_{\mathrm{tot}} .
 \label{d:queries-count}
\end{equation}
There are $d_{\mathrm{tot}}$ digit round trips. The seed, any initial Bell half, the index of $r(j)$ and the carrier fit in one initial message. The carrier and the qubits used to erase that index fit in one final message. Counting those separately gives at most $2d_{\mathrm{tot}}+2$ one-way messages. Since $d_{\mathrm{tot}}\le\log_4 N$, both counts are $O(\log_2 n)$.

\subsection{Counting the transmitted qubits}\label{d:comm}
An $(n+1)$-dimensional carrier crosses the link twice. Each of the $d_{\mathrm{tot}}$ base-four digits costs one qubit in each direction by Lemma~\ref{lem:round}. A single Bell pair suffices for all $d_{\mathrm{tot}}$ exchanges because each exchange restores it. Starting from a product state across laboratories, Alice sends one half to Bob at a cost of one qubit when $d_{\mathrm{tot}}>0$. All contributions for the even-input circuit are listed below.
\begin{center}
\begin{tabular}{@{}lcc@{}}
\toprule
Transmission & Alice to Bob & Bob to Alice\\
\midrule
Carrier register $\carr$ & $\lceil\log_2(n+1)\rceil$ & $\lceil\log_2(n+1)\rceil$\\
One digit at a time, over $d_{\mathrm{tot}}$ slots & $d_{\mathrm{tot}}$ & $d_{\mathrm{tot}}$\\
Index of the reference spin and its erasure & $h_{\mathrm{ref}}$ & $\lceil h_{\mathrm{ref}}/2\rceil$\\
Initial half of the reusable Bell pair & $\mathbf 1_{\{d_{\mathrm{tot}}>0\}}$ & $0$\\
Seed index in Eq.~\eqref{d:list} & $\lceil\log_2 L\rceil$ & $0$\\
\bottomrule
\end{tabular}
\end{center}
Adding the transmitted qubits in both directions gives
\begin{equation}
 C(n)=2\lceil\log_2(n+1)\rceil+2d_{\mathrm{tot}}+h_{\mathrm{ref}}+\lceil h_{\mathrm{ref}}/2\rceil
       +\mathbf 1_{\{d_{\mathrm{tot}}>0\}}+\lceil\log_2 L\rceil .
 \label{d:totalcost}
\end{equation}
\medskip
\noindent\textit{Counting the reference spins.}
By Eq.~\eqref{c:word}, each allowed reference spin $r(j)$ determines its depth $d$. Counting the possible prefixes at each depth therefore bounds the $h_{\mathrm{ref}}$-bit description of its rank. The capacities in Eq.~\eqref{c:capacities} give $2d_{\rm tot}\le\log_2 n$. At the largest depth $d=d_{\rm tot}$, the leading word $\lfloor j/4^d\rfloor$ has at most $4A^2$ possible values since $N/4^d<4A^2$. At any smaller selected depth $d$, the parent prefix $p=\lfloor j/4^{d+1}\rfloor$ fails at least one budget in Eq.~\eqref{c:word}. Since $w_{d+1}=(4^{d+1}-1)/3$, its index satisfies
\[
 0\le p<A/3\qquad\text{or}\qquad
 N/4^{d+1}-1<p\le N/4^{d+1} .
\]
There are at most $\lceil A/3\rceil+1\le A$ such integers for integer $A\ge6$. Each has at most four child prefixes, so
\[
 \#\{r(0),\ldots,r(N)\}\le 4A^2+4A d_{\rm tot},
 \qquad h_{\mathrm{ref}}=O(\log_2 t).
\]
The two carrier transmissions cost $2\log_2 n+O(1)$. The seed uses $O(\log_2 t)$ qubits by Eq.~\eqref{d:list}. Together with Eqs.~\eqref{d:dilation} and~\eqref{d:queries-count}, this gives $C(n)\le3\log_2 n+O(\log_2\log_2 n)$ and $\eta_n=O(t^{-3})$ with exactly $n$ queries. The $1+d_{\rm tot}$ blocks in Eq.~\eqref{d:queries-count} give the block count in Theorem~\ref{thm:result}.

\subsection{Odd and small inputs}\label{e:parity}
For odd $n$, run the even protocol on $n-1$ qubits and send the remaining qubit to Bob and back with the data carrier. Bob applies $U$ to this extra qubit once in the coarse query block. The seed conjugations act only on the even protocol's qubits. The resulting circuit uses $(n-1)+1=n$ queries. Writing the input size explicitly, for odd $n\ge3$ we obtain
\[
 \mathcal P_{U,n}=\mathcal P_{U,n-1}\otimes\Ad(U),\qquad
 C(n)=C(n-1)+2,\qquad \eta_n=\eta_{n-1}.
\]
The error equality allows arbitrary entanglement across the split. For $n=1$ or a finite exceptional size, sending all qubits to Bob and back gives $C(n)=2n$ and $\eta_n=0$ with $n$ queries in a single block.

\section{Local computational complexity}\label{app:local-cost}

How expensive are the local operations in our protocol? In the standard circuit model, with arbitrary one-qubit gates, CNOTs, clean ancillas, and all-to-all connectivity within each laboratory, we can choose the isometric completions in Appendix~\ref{app:C} so that a single run requires at most
\begin{equation}
 G_{\rm Alice}=O(n^3),\qquad G_{\rm Bob}=O(n^2)
 \label{eq:local-gate-cost}
\end{equation}
local gates and $O(n)$ local qubits per laboratory, counting the $n$ queries to $U$ and the transmitted qubits separately. Below, we build explicit circuits for Alice and Bob assuming exact rotation angles, and then address both compilation into a finite gate set and the one-time classical preprocessing needed to generate the circuit tables and seed list.

Throughout, we take $n$ even and write $q=\lceil\log_2(n+2)\rceil$. Let $H$ and $L$ be the numbers of distinct reference labels and seed gates. From Sec.~\ref{d:comm} and Eq.~\eqref{d:list}, these scale only polylogarithmically: $d_{\rm tot}=O(q)$, $H=O(q^{40})$, and $L=O(q^{13})$. Recall that the coarse block holds $2N_*$ query wires ($2j_*$ carrying the selected spin), while fine slot $i$ holds $2N_i$ query wires ($2j_i$ for the selected spin and $2(N_i-j_i)$ for singlet pairs). Every excitation count, band index, or offset in any block fits in $O(q)$ bits.

\subsection{Alice's gates}

Almost everything Alice does costs only $O(n\,\mathrm{polylog}\,n)$ gates. Her $O(n^3)$ scaling comes from just two subroutines: the Schur transform and the dense carrier encoding, together with their inverses.

\medskip
\noindent\textit{Seed, input conjugation, and Schur transform.}
To prepare the uniform superposition over the $L$ seed indices, Alice uses a binary tree of prefix probabilities. Since a uniformly controlled one-qubit gate on $b$ control bits takes $O(2^b)$ elementary gates~\cite{local-multiplex}, this preparation uses $O(L)$ gates. Copying the seed to Bob takes $\lceil\log_2 L\rceil$ CNOTs, and creating the reusable Bell pair (when $d_{\rm tot}>0$) needs one Hadamard and one CNOT.

To apply $g_a^{\otimes n}$ to her input, Alice cycles through each seed $a=1,\ldots,L$: she raises an equality flag, applies $g_a$ to all $n$ qubits conditioned on that flag, and uncomputes the flag. This step and its inverse at the end each cost $O(L(n+\log_2 L))$ gates. For the Schur transform, Alice couples one qubit at a time and keeps the sequence of spin-increment bits as the multiplicity label~\cite{local-schur}. Each of the $n-1$ steps updates the irrep basis label reversibly (using $O(q)$ gates) and applies a two-dimensional Clebsch--Gordan gate controlled on both the previous spin and the updated collective $z$-spin eigenvalue. Because both controls take $O(n)$ values, the table of rotation angles takes $O(n^2)$ gates per step. Running the Schur transform and later inverting it therefore cost $O(n^3)$ gates each.

\medskip
\noindent\textit{Messages and carrier coding.}
Using her retained spin $j$, Alice reads the reference rank and the binary suffix $j-r(j)$ from a public table by checking an equality flag for each of the $N+1$ possible spins. Writing these registers and later uncomputing them takes $O(nq)$ gates, and copying the reference rank costs $O(\log_2 H)$ gates. The base-four digits $z_i$ are simply consecutive two-bit slices of $j-r(j)$ starting from the least significant bits, so Alice's controlled Pauli gates around each digit exchange cost $O(1)$ per digit. The final Bell corrections for erasing Bob's copy of the reference rank take $O(\log_2 H)$ gates.

For the carrier, the columns of $I_{r(j)}^\dagger F_j$ in each sector $j$ are orthonormal vectors in an $(n+1)$-dimensional space. Completing them to a unitary and padding to $\lceil\log_2(n+1)\rceil$ qubits gives a dense unitary that can be synthesized in $O(n^2)$ gates~\cite{local-dense}. Alice loops over the $N+1$ sectors, computing one spin-equality flag per sector to control each elementary gate, absorbing any scalar sector phase onto the flag, and uncomputing. Both encoding and decoding thus take $O(n^3)$ gates. To handle leakage outside the code space during decoding, Alice compares the excitation count in the irrep register with $2j$ after inverting the sector unitary. If the count exceeds $2j$, she swaps it into fresh work, keeps the failure flag, and resets the output excitation count to zero. These comparisons and controlled swaps take $O(q)$ gates and realize the required isometric extension on the orthogonal complement. Inverting the Schur transform and undoing the seed gate finish her circuit, giving $G_{\rm Alice}=O(n^3)$.

\subsection{Bob's gates}

Bob avoids the $O(n^3)$ bottleneck because he never performs a full Schur transform or synthesizes an arbitrary $n$-level unitary. Instead, his entire circuit is built from two simpler primitives: a variable-spin Dicke preparation circuit and a label permutation.

\medskip
\noindent\textit{Dicke preparation and label permutations.}
In any block of $2N_i$ query wires (taking $i=*$ for the coarse block), a single Dicke circuit handles every selected spin $j_i$, even in superposition. Starting from an excitation count $\ket{m}$ and $2N_i$ wires in $\ket{0}$, Bob sweeps backward over the wires $r=2N_i,2N_i-1,\ldots,1$. Whenever $r\le 2j_i$ and the current count $a$ satisfies $a\le r$, he applies a one-qubit gate to wire $r$ mapping $\ket{0}$ to $\sqrt{1-a/r}\ket{0}+\sqrt{a/r}\ket{1}$, and then decrements the counter if wire $r$ is in $\ket{1}$. For $a>r$, wire $r$ is left untouched; to keep the decrement unitary on the whole register, it acts cyclically on $0,\ldots,2N_i$ and fixes all other codes. By the Dicke recursion, this maps
\[
 \ket m\ket{0^{2N_i}}\longmapsto
 \ket0\ket{2j_i,m}\ket{0^{2(N_i-j_i)}}\qquad(0\le m\le 2j_i).
\]
At each wire $r$, the controlled rotation table uses $O(2N_i+1)$ gates, while the comparison and reversible decrement use $O(\log_2^2(2N_i+2))$ gates. The full forward or inverse circuit therefore costs $O((2N_i+1)^2)$ gates.

In the coarse block, the data register already holds the excitation count $m$. In a fine slot, however, Bob first has to translate the band-and-offset label into $m$ for the active pair $(r(j),z_i)$. Since the map $J_{i,2j_i}\ket{2j_i,m}\mapsto\ket{0,m}$ is injective on its $2j_i+1$ inputs, closing its directed paths on the union of its domain and image turns it into a permutation supported on at most $2(2j_i+1)$ labels. Each transposition on $O(q)$ bits takes $O(q^2)$ gates using a Gray-code path and reversible equality controls. Because a block has at most $4H$ possible settings of $(r(j),z_i)$, Bob computes one equality flag per setting to control the corresponding permutation. Looking up (and later uncomputing) the reference wire counts and active-slot flags from $r(j)$ costs $O(H(d_{\rm tot}+1)q)$ gates, and adding or subtracting the shifted digit $z_i4^i$ takes $O(q)$ gates per block.

\medskip
\noindent\textit{Unpacking and returning the carrier.}
With these two primitives in hand, Bob unpacks the first $2r(j)+1$ carrier states $\ket{y}_{\carr}$ in four stages. He first prepares $\ket{2r(j),y}$ on $n$ temporary wires using the capacity-$n$ Dicke circuit. Controlled on $r(j)$, he then routes these $2r(j)$ wires into the first $2j_*$ positions of the coarse block and the first $2j_i(0)$ positions of each fine slot $i$, which takes at most $n-1$ swaps per reference label. Next, he applies the inverse block Dicke circuits to pull out the individual block counts, and finally runs the inverse label permutations to encode the fine-slot counts as bands and offsets. By the splitting identity in Eq.~\eqref{e:dicke-split}, this produces $W_{r(j)}\ket{2r(j),y}$ and resets all temporary wires to zero.

What about the remaining carrier levels $y>2r(j)$? When $d_{\rm tot}>0$, Bob parks them in the unused band $h_0=2N_0$ of fine slot $0$, which never appears in any $W_j$. Writing $v=y-2r(j)-1$, he stores $v\bmod(2N_*+1)$ as the coarse count and $\lfloor v/(2N_*+1)\rfloor$ as the slot-$0$ offset, setting all other labels to zero. Since $2N_*\ge n/2$, the quotient is at most one. This reversible map takes $O(q)$ gates, and the unused band lets Bob cleanly uncompute the branch flag. (When $d_{\rm tot}=0$, the carrier already stores a coarse count directly.)

Summing these pieces, the unpacker uses
\[
 O\!\left(n^2+H\left[n+(d_{\rm tot}+1)q+(n+d_{\rm tot}+1)q^2\right]\right)=O(n^2)
\]
gates, because $(2N_*+1)+\sum_{i=0}^{d_{\rm tot}-1}(2N_i+1)=n+d_{\rm tot}+1$ and $Hq^2=o(n)$. To repack the carrier at the end, Bob runs the unpacker backward and verifies that its auxiliary outputs are zero and $y\le n$. Whenever the check fails, he keeps the carrier contents and failure flag in local work and sends a zeroed carrier instead. Repacking thus costs one unpacker pass plus $O(n+(d_{\rm tot}+1)q)$ gates, while the query work remains at Bob's site throughout.

\medskip
\noindent\textit{Query blocks, erasures, and local space.}
In the coarse block, and in each fine slot after Bell decoding, Bob applies the label permutation and forward Dicke circuit, then prepares a singlet on each wire pair beyond $2j_i$ using a length comparison and a controlled constant-size circuit per pair. He conjugates every wire with $g_a^{-1}$ before querying $U$ and $g_a$ afterward, and then undoes the singlet preparation, Dicke circuit, and label permutation. Every operation is unitary on the full register space, including outside the selected subspace.

Adding up the query blocks gives $O((2N_*+1)^2+\sum_{i=0}^{d_{\rm tot}-1}(2N_i+1)^2)=O(n^2)$ gates for the two Dicke passes, $O(H(n+d_{\rm tot}+1)q^2+H(d_{\rm tot}+1)q)$ for label permutations and lookups, $O(nq)$ for singlet controls, and $O(L[n+(d_{\rm tot}+1)\log_2 L])$ for the seed conjugations. Bell decoding and its inverse take one CNOT and one Hadamard apiece, and erasing the reference rank costs $O(\log_2 H)$ gates. Altogether, Bob uses $G_{\rm Bob}=O(n^2)$ gates.

For local memory, each laboratory needs only $n$ data or query wires, the multiplicity path, and a reusable linear-size scratch register; the $O((d_{\rm tot}+1)q)$ label and control bits fit easily inside $O(n)$ qubits. For odd $n$, forwarding the extra qubit adds at most $O(1)$ local swaps, and finite exceptional sizes are handled by direct forwarding (Sec.~\ref{e:parity}).

\section{Communication lower bounds}\label{app:optimality}

Fix a protocol with a prescribed message schedule and exactly $n$ queries.
The laboratories start in a product state. We purify their initial
auxiliary states locally and implement local operations by isometries,
retaining their work registers. Alice's $n$-qubit input and output
registers are $Q$ and $O$, with the same choice of basis. The reference
$X$ is untouched and is counted on Alice's side. A snapshot is the joint
state of the reference and both laboratories at a specified point in the
circuit, with each message assigned to its holder at that point.
At the output, $E_A$ and $E_B$ collect all final work registers of Alice
and Bob, respectively. Their joint register $E=E_AE_B$ is the environment
of the purified protocol. Thus the final joint state is on $XOE_AE_B$,
and tracing out $E$ gives the state tested for channel accuracy.

Write $dU$ for normalized Haar measure on $\grp{SU}(2)$. For $t$ qubits,
the spin $j$ runs from $(t\bmod 2)/2$ to $t/2$ in unit steps. Write
$d_j=2j+1$ and $D_t=\sum_j d_j^2=\binom{t+3}{3}$, including $D_0=1$.

\subsection{The Holevo limit}\label{d:converse}
The Holevo information of an ensemble $\{p_x,\rho_x\}$ is
$S(\sum_x p_x\rho_x)-\sum_x p_x S(\rho_x)$, with entropy in bits~\cite{holevo1973}.
The orbit of any pure probe under $U^{\otimes n}$
spans at most $D_n$ dimensions. Indeed, its output ket is a sum of fixed
vectors with coefficients $[D_j(U)]_{mm'}$ by the Schur decomposition.
The average state for any distribution of $U$ therefore has entropy at
most $\log_2D_n$. Purification and data processing give the same upper
bound on the Holevo information for a mixed probe.

To attain the bound, fix a unit multiplicity ket $\ket{\alpha_j}$ for
each spin. Let $\spc K_j=\spc R_j\otimes\operatorname{span}\{\ket{\alpha_j}\}$
and choose mutually orthogonal $d_j$-dimensional subspaces
$\spc X_j\subseteq\spc H_X$. Write $I_{\spc K_j}$ and $I_{\spc X_j}$
for their identities, extended by zero on the respective orthogonal
complements. Define the maximally entangled ket on $\spc X_j\otimes\spc K_j$
and the probe $\ket\Psi$ by
\begin{equation}
 \ket{\Phi^{(j)}}=\frac{1}{\sqrt{d_j}}\sum_{m=0}^{2j}
     \ket{j,m}_X\ket{2j,m}\ket{\alpha_j},\qquad
 \ket\Psi=\frac{1}{\sqrt{D_n}}\sum_j d_j\ket{\Phi^{(j)}}.
 \label{d:probe}
\end{equation}
For $\ket{\Psi_U}=(I_X\otimes U^{\otimes n})\ket\Psi$, Schur orthogonality
removes cross terms between spins and gives
\begin{equation}
 \int\ket{\Psi_U}\bra{\Psi_U}\,dU=\frac{\Pi}{D_n},\qquad
 \Pi=\sum_j I_{\spc X_j}\otimes I_{\spc K_j},\qquad \Tr\Pi=D_n.
 \label{g:orbit-mean}
\end{equation}
The output kets are pure, so the Haar ensemble has Holevo information
$\log_2D_n$.

\begin{figure}[tb]
\centering
\resizebox{\linewidth}{!}{%
\begin{tikzpicture}[x=1cm,y=1cm,>=stealth,font=\sffamily\small,
  block/.style={draw,rounded corners=2pt,fill=black!4,align=center,
                minimum width=1.65cm,minimum height=.84cm},
  tag/.style={fill=white,inner sep=2pt},
  guide/.style={densely dotted,black!45},
  span/.style={<->,thin}]
\colorlet{fromAlice}{blue!55!black}
\colorlet{fromBob}{orange!65!black}

\foreach \y/\lab in {1.05/Alice,0/Bob}{
  \node[anchor=east,font=\sffamily\bfseries] at (0,\y) {\lab};
  \draw[->,black!60] (0,\y) -- (16,\y);
}
\foreach \x/\idx/\id in {2.0/1/first,6.05/i/bi,9.55/{i+1}/bj,13.6/k/last}{
  \node[block] (\id) at (\x,0) {Block $\idx$\\$n_{\idx}$ queries};
}
\foreach \x in {4.65,10.95}
  \node[tag] at (\x,0) {$\cdots$};

\foreach \x/\idx in {3.55/1,7.80/i,12.05/{k-1}}{
  \node[above] at (\x,1.05) {Gap $\idx$};
  \draw[->,semithick,fromAlice] (\x-.13,1.05) -- (\x-.13,0);
  \draw[->,semithick,fromBob]   (\x+.13,0) -- (\x+.13,1.05);
}
\draw[|-|] (first.east |- 0,1.95) --
  node[tag]{Over all $k-1$ gaps\qquad
    \textcolor{fromAlice}{$\downarrow\,a$ qubits}\qquad
    \textcolor{fromBob}{$\uparrow\,b$ qubits}}
  (last.west |- 0,1.95);

\node[above] at (.55,1.05) {Initial};
\draw[<->] (.42,1.05) -- node[right] {$p_1$} (.42,0);
\node[above] at (15.35,1.05) {Final};
\draw[->,dashed,black!65] (15.12,1.05) -- (15.12,0);
\draw[->] (15.46,0) -- node[right] {$q_k$} (15.46,1.05);

\coordinate (pre)  at (0,-.85);
\coordinate (post) at (16,-1.45);
\draw[guide] (0,0) -- (pre);
\draw[guide] (last.west) -- (last.west |- pre);
\draw[guide] (first.east) -- (first.east |- post);
\draw[guide] (16,0) -- (post);
\draw[span] (pre) -- node[tag]
  {Before block $k$\qquad $p_k=p_1+a+b$ qubits exchanged
   \qquad $u_k=n-n_k$ queries} (last.west |- pre);
\draw[span] (first.east |- post) -- node[tag]
  {After block $1$\qquad $q_1=b+q_k$ qubits returned to Alice
   \qquad $v_1=n-n_1$ queries} (post);
\end{tikzpicture}%
}
\caption{\textbf{Communication and query schedule of a general protocol.}
Bob makes $n_i$ queries to $U$ in block $i$, with $\sum_{i=1}^{k}n_i=n$.
The arrows in each gap count qubits sent in either direction, in any order.
For $r\in\{1,k\}$, $p_r$ counts all qubits exchanged before block $r$,
and $q_r$ counts qubits returned to Alice after it. There are
$u_r=\sum_{i<r}n_i$ earlier queries and $v_r=\sum_{i>r}n_i$ later queries,
so $u_1=v_k=0$. The dashed arrow accounts for any final Alice-to-Bob
qubits, giving $C(n)\ge p_k+q_k$. For $k=1$, $a=b=0$.}
\label{fig:query-block-schedule}
\end{figure}
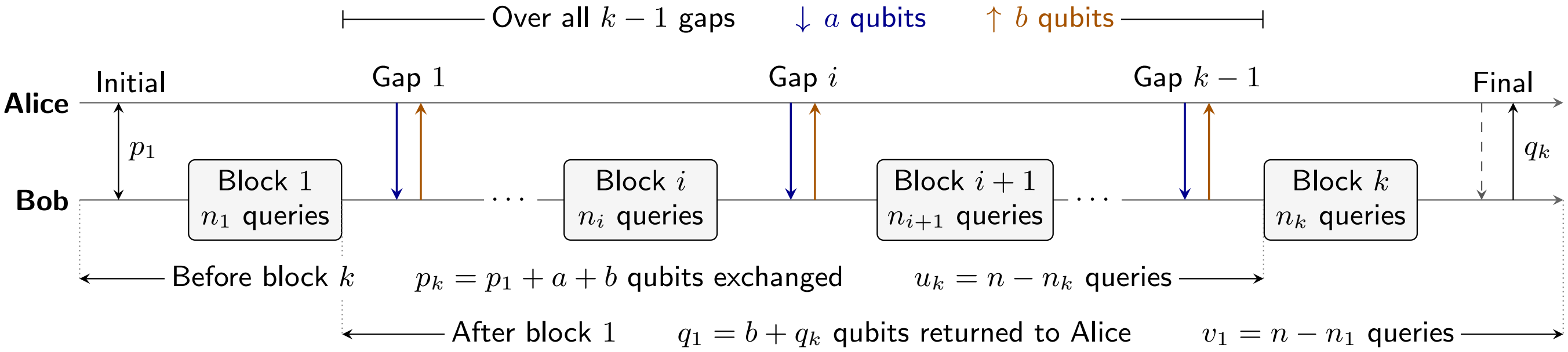

For any fixed pure probe, let $Y$ consist of Alice's current registers
and $X$. Let $P_Y$ project onto the span of the supports of her
marginals $\rho_Y(U)$ over all $U$. Initially $\rank(P_Y)=1$.
If Alice receives a register $M$ of dimension $d$, then
\[
 \Tr[((I_Y-P_Y)\otimes I_M)\rho_{YM}(U)]
 =\Tr[(I_Y-P_Y)\rho_Y(U)]=0 .
\]
Positivity implies that $P_Y\otimes I_M$ supports every $\rho_{YM}(U)$,
so $\rank(P_{YM})\le d\,\rank(P_Y)$. If Alice sends $M$, write
$P_{YM}=\sum_i\ket{s_i}\bra{s_i}$ in an orthonormal basis of its range.
Since $\rho_{YM}(U)\preceq P_{YM}$, the retained state obeys
\[
 \rho_Y(U)\preceq\Tr_M P_{YM}
 =\sum_{i,m}\ket{s_{im}}\bra{s_{im}},\qquad
 \ket{s_{im}}=(I_Y\otimes\bra m)\ket{s_i},
\]
where $\{\ket m\}_{m=1}^d$ is an orthonormal basis of $M$. These
$d\,\rank(P_{YM})$ kets span a common support, so
$\rank(P_Y)\le d\,\rank(P_{YM})$.
Alice's local isometries preserve the common rank, and Bob's local
operations leave her marginal invariant. Each transmitted qubit therefore
at most doubles the common rank on Alice's side.

At the output for $\ket\Psi$, Alice's marginal $\rho_{XOE_A}(U)$ is
obtained by tracing out $E_B$. Take $P=P_{XOE_A}$. The test
$\ket{\Psi_U}\bra{\Psi_U}\otimes I_{E_A}$ on $XOE_A$ accepts
with probability at least $1-\eta_n$ by Eq.~\eqref{eq:main-error}.
Since $\rho_{XOE_A}(U)\preceq P$ for all $U$, averaging the test and
using Eq.~\eqref{g:orbit-mean} gives
\[
 1-\eta_n\le\frac{\Tr[(\Pi\otimes I_{E_A})P]}{D_n}
          \le\frac{2^{C(n)}}{D_n}.
\]
Consequently every protocol with $\eta_n\to0$ satisfies the Holevo limit
\begin{equation}
 C(n)\ge\log_2\binom{n+3}{3}+\log_2(1-\eta_n)
       =3\log_2 n-O(1).
 \label{eq:holevo-converse}
\end{equation}

\subsection{Proof of Theorem~\ref{theo1}}

As shown in Fig.~\ref{fig:query-block-schedule}, for $r\in\{1,k\}$,
let $p_r$ count all qubits exchanged before its first query and $q_r$
count all qubits Bob sends to Alice after its last query. The numbers
of queries before and after the block are
\[
 u_r=\sum_{s<r}n_s,\qquad v_r=\sum_{s>r}n_s .
\]
The two probes below test the same fixed schedule. For $q_r$ we follow
Alice's marginal through the remaining messages. For $p_r$ we bound the
probability of passing a joint test on the output and final work registers
from the support available after block $r$.

\medskip
\noindent\textit{Communication after a block.}
We use the following estimate twice. Between $t$ queries, allow arbitrary
$U$-independent linear maps. Each matrix element $s(U)$ of the resulting
circuit is a linear combination of products of $t$ entries of $U$,
hence of entries of $U^{\otimes t}$. By Schur orthogonality their span has
orthonormal basis $f_{jmm'}(U)=\sqrt{d_j}[D_j(U)]_{mm'}$, with $j$ ranging
over the spins of $t$ qubits. Unitarity gives
$\sum_{jmm'}|f_{jmm'}(U)|^2=\sum_j d_j^2=D_t$.
Cauchy--Schwarz applied to the expansion of $s$ in this basis gives
\begin{equation}
 |s(U)|^2\le D_t\int |s(V)|^2\,dV .
 \label{eq:query-eval}
\end{equation}
For $t=0$ the sole basis function is $1$.

Run the protocol on $\ket\Psi$ of Eq.~\eqref{d:probe}. Just before block
$r$, its joint ket $\ket{w_U}$ has used $u_r$ queries. Apply
Eq.~\eqref{eq:query-eval} to $s(U)=\langle h|w_U\rangle$ for every
$\ket h$ and trace out Bob. Alice's state, including $X$, then obeys
$\rho_Y(U)\preceq D_{u_r}\sigma_Y$, where $\sigma_Y=\int\rho_Y(V)\,dV$.
Bob's local operations preserve her marginal. Alice's local channels,
including tracing out an outgoing message, preserve an inequality
$\rho_Y(U)\preceq\lambda\sigma_Y$ by acting on both sides.

Receiving a register $M$ of dimension $d$ gives
\[
 \rho_{YM}(U)\preceq d\,\rho_Y(U)\otimes I_M
       \preceq d^2\lambda\,(\sigma_Y\otimes I_M/d).
\]
For the first inequality, put $Q_m=I_Y\otimes\ket m\bra m$ for an
orthonormal basis of $M$. Writing $\rho=\rho_{YM}(U)$,
$\|\sqrt\rho\sum_mQ_m\ket h\|^2\le d\sum_m\|\sqrt\rho Q_m\ket h\|^2$
gives $\rho\preceq d\sum_m Q_m\rho Q_m$. Each diagonal block is bounded
by their sum $\Tr_M\rho=\rho_Y(U)$. The comparison state in parentheses
has trace one. After all $q_r$ return qubits and removal of Alice's final
work register $E_A$, her state on $XO$ is therefore bounded by
$D_{u_r}2^{2q_r}\sigma_{XO}$ for a fixed density operator $\sigma_{XO}$.
The test $\ket{\Psi_U}\bra{\Psi_U}$ accepts with probability at least
$1-\eta_n$ by Eq.~\eqref{eq:main-error}. Its Haar average is $\Pi/D_n$
by Eq.~\eqref{g:orbit-mean}, so
\begin{equation}
 1-\eta_n\le\frac{D_{u_r}2^{2q_r}}{D_n}\Tr(\Pi\sigma_{XO}),
 \qquad q_r\ge\tfrac12\log_2\!\frac{(1-\eta_n)D_n}{D_{u_r}} .
 \label{eq:profile-return}
\end{equation}

\medskip
\noindent\textit{Testing the output and the final work registers.}
To bound $p_r$, use a maximally entangled probe on one copy of
each spin and its reference. With $\spc K=\bigoplus_j\spc K_j$ and
$R_n=\sum_j d_j=\lfloor(n+2)^2/4\rfloor$, it is
\[
 \ket\Omega=\sum_j\sqrt{d_j/R_n}\ket{\Phi^{(j)}},\qquad
 \rho_\Omega:=\Tr_X\ket\Omega\bra\Omega=I_{\spc K}/R_n,\qquad
 \ket{\Omega_U}=(I_X\otimes U^{\otimes n})\ket\Omega .
\]
We first test the actual output against the ideal output for the same
input. For fixed $U$, accuracy limits how much the residual ket in $E$
can depend on the input. To compare different gates we also use the
budget of exactly $n$ queries.

Write $W_U:\spc H_Q\to\spc H_O\otimes\spc H_E$ for the isometry of the
purified protocol and
$K_s(U)=(I_O\otimes\bra s_E)W_U$ in a fixed basis of $E$.
For an input density operator $\rho$, choose any purification
$\ket{\phi_\rho}_{XQ}$ and put
$\ket{\phi_{\rho,U}}=(I_X\otimes U^{\otimes n})\ket{\phi_\rho}$.
Projection onto $\ket{\phi_{\rho,U}}$ leaves the unnormalized vector
$e_\rho(U)\in\spc H_E$ given by
\[
 e_\rho(U):=(\bra{\phi_{\rho,U}}\otimes I_E)(I_X\otimes W_U)\ket{\phi_\rho}
 =\sum_s\Tr[\rho (U^\dagger)^{\otimes n}K_s(U)]\ket s_E .
\]
Its squared norm is the acceptance probability, in $[1-\eta_n,1]$
by Eq.~\eqref{eq:main-error}. The trace formula depends only on $\rho$
and is linear in $\rho$. For any mixture
$\bar\rho=\sum_i w_i\rho_i$ this gives, at fixed $U$,
\[
 \sum_i w_i\|e_{\rho_i}(U)-e_{\bar\rho}(U)\|^2
 =\sum_i w_i\|e_{\rho_i}(U)\|^2-\|e_{\bar\rho}(U)\|^2\le\eta_n .
\]
Two equally weighted inputs thus leave kets within $2\sqrt{\eta_n}$
in vector norm. We use the same identity for three inputs below.

Write $g(U)=e_{\rho_\Omega}(U)$. Fix any $H\in\grp{SU}(2)$ and diagonalize
it as $H=H(\alpha)$, where
$H(\theta)=e^{i\theta}\ket{v_+}\bra{v_+}+e^{-i\theta}\ket{v_-}\bra{v_-}$.
For fixed $T\in\grp{SU}(2)$ set $U_\theta=H(\theta)T$ and
$f(\theta)=g(U_\theta)$. Two further inputs
$\ket{\psi_\pm}=(T^\dagger\ket{v_\pm})^{\otimes n}$ have ideal outputs
$e^{\pm in\theta}\ket{v_\pm}^{\otimes n}$. Their residual kets are
\[
 f_\pm(\theta)=e^{\mp in\theta}
   (\bra{v_\pm}^{\otimes n}\otimes I_E)W_{U_\theta}\ket{\psi_\pm}.
\]
Each query contributes powers $e^{\pm i\theta}$, so $W_{U_\theta}$
has frequencies between $-n$ and $n$. Thus $f_+$ has only nonpositive
frequencies and $f_-$ has only nonnegative frequencies.

Use $\widehat F(\ell)=\int_0^{2\pi}e^{-i\ell\theta}F(\theta)\,
d\theta/(2\pi)$ for a circle Fourier coefficient, $\ell\in\mathbb Z$.
Set $f_{\rm mix}=(f+f_++f_-)/3$. The mixture identity applied to
$\rho_\Omega,\ket{\psi_+}\bra{\psi_+},\ket{\psi_-}\bra{\psi_-}$ bounds
the sum of their squared distances from $f_{\rm mix}$ by $3\eta_n$
at every $\theta$. At each $\ell\ne0$, one of $\widehat f_+(\ell)$ and
$\widehat f_-(\ell)$ vanishes. Parseval's identity therefore gives
\[
 \frac12\sum_{\ell\ne0}\|\widehat f(\ell)\|^2
 \le\int_0^{2\pi}\bigl(\|f-f_{\rm mix}\|^2+
       \|f_+-f_{\rm mix}\|^2+\|f_--f_{\rm mix}\|^2\bigr)
       \frac{d\theta}{2\pi}\le3\eta_n .
\]
Indeed, at each nonzero frequency two terms in Parseval's sum give
$\|x-y\|^2+\|y\|^2\ge\|x\|^2/2$, with
$x=\widehat f(\ell)$ and $y=\widehat f_{\rm mix}(\ell)$.

Still at fixed $H,T$, Parseval applied to the shift by $\alpha$ gives
\[
 \int_0^{2\pi}\|f(\theta+\alpha)-f(\theta)\|^2\,\frac{d\theta}{2\pi}
 =\sum_{\ell\ne0}|e^{i\ell\alpha}-1|^2\|\widehat f(\ell)\|^2
 \le 24\eta_n .
\]
Average first over Haar random $T$. Since $H(\theta)T$ is Haar and
$H(\theta+\alpha)=H H(\theta)$, the left-hand side becomes
$\int\|g(HT)-g(T)\|^2\,dT$. Next, average over an independent Haar $H$.
Then $HT$ and $T$ are independent Haar gates. Expanding the squared
distance gives $2(\int\|g(U)\|^2dU-\|\bar g\|^2)$ with
$\bar g=\int g(U)\,dU$. Hence
$\|\bar g\|^2\ge (1-\eta_n)-12\eta_n$. 

For $\eta_n<1/13$, the mean residual ket is nonzero. Define the environment test ket
$\ket{e_\star}_E=\bar g/\|\bar g\|$ and $\ket{y_U}=\ket{\Omega_U}_{XO}\otimes\ket{e_\star}_E$.
After projecting the actual output onto $\ket{\Omega_U}$, the residual ket is $g(U)$.
Testing it against the same $\ket{e_\star}_E$ for every $U$ gives
\begin{equation}
 \int|\bra{y_U}(I_X\otimes W_U)\ket\Omega|^2\,dU
 \ge\left|\int\langle e_\star|g(U)\rangle\,dU\right|^2
 =\|\bar g\|^2\ge1-13\eta_n .
 \label{eq:profile-overlap}
\end{equation}

\medskip
\noindent\textit{Communication before a block.}
At a snapshot, let $A,B$ be the registers currently held by Alice and
Bob, excluding $X$, and let $\ket{x_U}_{XAB}$ be their normalized joint
ket with $X$. Let $P$ project onto the common support on $XA$, so
$\widehat P\ket{x_U}=\ket{x_U}$ for $\widehat P=P\otimes I_B$.
Let the remaining circuit $S_U:\spc H_{AB}\to\spc H_{OE}$ contain
$t$ queries, with $\|S_U\|_{\rm op}\le1$ for every $U$.
Fix $U$. In Eq.~\eqref{eq:query-eval} take
$s(V)=\bra{y_U}(I_X\otimes S_V)\ket{x_U}$, varying only the gate in the
remaining circuit. Evaluating at $V=U$ and using Cauchy--Schwarz gives
\[
 |\bra{y_U}(I_X\otimes S_U)\ket{x_U}|^2
 \le D_t\int\|\widehat P(I_X\otimes S_V^\dagger)\ket{y_U}\|^2\,dV .
\]
To average the right-hand side over $U$, Schur orthogonality removes
cross terms between spins and sends each $\ket{\Phi^{(j)}}\bra{\Phi^{(j)}}$
to $(I_{\spc X_j}\otimes I_{\spc K_j})/d_j^2$. The weights $d_j/R_n$ in
$\ket\Omega$ give
\[
 \int\ket{y_U}\bra{y_U}\,dU
 =\frac1{R_n}\sum_j I_{\spc X_j}\otimes\tau_j,\qquad
 \tau_j=\frac{I_{\spc K_j}}{d_j}\otimes\ket{e_\star}\bra{e_\star}_E .
\]
For each fixed $V$, the positive operator
$\omega_{j,V}=\Tr_B(S_V^\dagger\tau_j S_V)$ on $A$ has trace
$\Tr(\tau_j S_VS_V^\dagger)\le\Tr\tau_j=1$. Thus $\omega_{j,V}\preceq I_A$.
Since the $\spc X_j$ are orthogonal, the $U$ integral of the squared norm is
$R_n^{-1}\Tr[P\sum_j I_{\spc X_j}\otimes\omega_{j,V}]\le\rank(P)/R_n$.
We obtain the same probability estimate for every such snapshot,
\begin{equation}
 \int|\bra{y_U}(I_X\otimes S_U)\ket{x_U}|^2\,dU
 \le D_t\,\frac{\rank(P)}{R_n}.
 \label{eq:profile-back-propagation}
\end{equation}
Take the snapshot immediately after block $r$, before any further
message. The $p_r$ qubits already exchanged give $\rank(P)\le2^{p_r}$
by the rank bound in Sec.~\ref{d:converse}. The remaining $v_r$ queries complete the
physical output on $\ket\Omega$. Its acceptance probability satisfies
both Eqs.~\eqref{eq:profile-overlap} and~\eqref{eq:profile-back-propagation}, so
\begin{equation}
 1-13\eta_n\le D_{v_r}\frac{2^{p_r}}{R_n},\qquad
 p_r\ge\log_2\!\frac{(1-13\eta_n)R_n}{D_{v_r}} .
 \label{eq:profile-prefix}
\end{equation}

\medskip
\noindent\textit{Messages in the gaps.}
We convert any $k$-block protocol into a single-block protocol with a
success flag at Bob. Every run uses the same $n$ queries and communicates
the same $C(n)$ qubits. If Alice sends $a$ qubits to Bob in the gaps of
the original protocol (Fig.~\ref{fig:query-block-schedule}), the flag
signals success with probability $4^{-a}$ for every $U$ and every input.
Conditioned on success, the channel is exactly the original $\mathcal P_U$,
so its diamond-norm error is $\eta_n$.

Keep the original protocol up to the first query. Alice then waits
while Bob makes all his queries. Bob can delay the $b$ qubits he would
have sent to Alice in the gaps simply by storing them. The difficulty
is that a later block may need Alice's reply to a message he has stored.
For each gap message $M$ that Bob would receive, we use teleportation
postselected on the Bell outcome that requires no correction.
When his circuit calls for $M$, Bob prepares two local registers of
dimension $d=\dim M$ in the state
$\ket{\Phi_d^+}_{\widetilde M M'}=d^{-1/2}\sum_i\ket i_{\widetilde M}\ket i_{M'}$.
He uses $M'$ as the input in place of $M$ and retains $\widetilde M$.

After the last query, the parties exchange the gap messages in their
original order. Bob delivers his stored messages, and Alice performs
her deferred operations and sends each $M$ to Bob. They then carry out
the original final operations and transmissions. Every message thus has
its original size and direction. Bob tests the pairs $M\widetilde M$
locally and flags success if every pair gives the outcome $\Phi_d^+$.
To see why this inserts Alice's actual message into Bob's earlier
circuit, allow $M$ to be entangled with arbitrary registers $L$. Then
\[
 (\bra{\Phi_d^+}_{M\widetilde M}\otimes I_{LM'})
 \left(\sum_i\ket{\psi_i}_L\ket i_M\otimes
      \ket{\Phi_d^+}_{\widetilde M M'}\right)
 =d^{-1}\sum_i\ket{\psi_i}_L\ket i_{M'} .
\]
The Bell bra commutes with Bob's subsequent gates on $M'$, so each
forward wire is restored with amplitude $1/d$. Multiplying these factors
gives $\prod_M(\dim M)^{-1}=2^{-a}$. The successful branch of the purified
circuit therefore acts as $2^{-a}W_U$, even on inputs entangled with a
reference. Tracing out the work registers gives the success subchannel
$4^{-a}\mathcal P_U$.

Now take the snapshot on input $\ket\Omega$ just after the last query.
Only the initial $p_1$ qubits have been exchanged, so the common support
on Alice's registers and $X$ has rank at most $2^{p_1}$. The remaining
operations on the successful branch form a query-free contraction $S$
satisfying
\[
 (I_X\otimes S)\ket{x_U}=2^{-a}(I_X\otimes W_U)\ket\Omega .
\]
The probability that Bob flags success and the test accepts is thus
$4^{-a}$ times the original acceptance probability. Combining the lower
bound on its Haar average from Eq.~\eqref{eq:profile-overlap} with the
upper bound from Eq.~\eqref{eq:profile-back-propagation} for $D_0=1$ gives
\begin{equation}
 2^{-2a}(1-13\eta_n)\le \frac{2^{p_1}}{R_n},\qquad
 p_1+2a\ge\log_2[(1-13\eta_n)R_n].
 \label{eq:profile-forward}
\end{equation}

\medskip
\noindent\textit{Combining the bounds.}
Message counting gives $p_k=p_1+a+b$, $q_1=b+q_k$ and $C(n)\ge p_k+q_k$.
In particular $C(n)$ bounds each of the four message counts
\[
 p_1+q_1,\qquad p_k+q_k,\qquad p_k+q_1-b,\qquad (p_1+2a)+q_1-a .
\]
Insert Eqs.~\eqref{eq:profile-return}, \eqref{eq:profile-prefix}
and~\eqref{eq:profile-forward} in these four expressions, using
$u_1=v_k=0$, $v_1=n-n_1$ and $u_k=n-n_k$. Taking the strongest gives
\[
 \begin{aligned}
 C(n)\ge{}&\log_2[(1-13\eta_n)R_n]+\tfrac12\log_2[(1-\eta_n)D_n]\\
 &-\min\{\log_2D_{n-n_1},\,\tfrac12\log_2D_{n-n_k},\,b,\,a\}.
 \end{aligned}
\]
Finally $\log_2R_n=2\log_2 n+O(1)$, and
$(t+1)^3/6\le D_t\le(t+1)^3$ gives $\log_2D_t=3\log_2(t+1)+O(1)$
uniformly for $t\ge0$. The error-dependent logarithms tend to zero.
This proves Theorem~\ref{theo1} for every block schedule, including
$k=1$, when $a=b=0$ and $n_1=n_k=n$.\hfill$\square$

\section{Proofs of the lemmas}\label{app:proofs}
We prove the spin splitting and alignment estimates, the carrier and loader constructions, and the matrix sampling bound. The proofs follow the order of the statements in Appendices~\ref{app:B}--\ref{app:D}.

\subsection{Proof of Lemma~\ref{lem:spin}. Spin decomposition and splitting}\label{e:spin}
\begin{proof}
We first justify the spin decomposition used in Eq.~\eqref{b:schur}. In the Dicke basis of $\spc{R}_{k/2}$ the collective $z$ generator has distinct eigenvalues $k/2-m$. The lowering generator sends $\ket{k,m}$ to $\sqrt{(k-m)(m+1)}\ket{k,m+1}$, as follows by counting the $m+1$ strings that can contribute to each output string. Thus every invariant orthogonal projector is diagonal with equal successive diagonal entries, proving irreducibility. Tensoring $\Sym^k(\mathbb C^2)$ with one qubit contains the completely symmetric summand $\Sym^{k+1}(\mathbb C^2)$. For $k\ge1$ the second summand is the image of
\[
 \ket\chi\ \longmapsto\
 (\Pi_{\Sym^k}\otimes I)(\ket\chi\otimes\ket\omega),
 \qquad \ket\chi\in\Sym^{k-1}(\mathbb C^2),
\]
where $\Pi_{\Sym^k}$ projects the first $k$ qubits onto their symmetric subspace. The map intertwines the two representations of the gate. It is nonzero on $\ket0^{\otimes(k-1)}$ and its range is orthogonal to the completely symmetric summand, since the completely symmetric projector annihilates the original singlet pair. Irreducibility makes the map a scalar times an isometry onto its image. The two dimensions $k+2$ and $k$ sum to $2(k+1)$, so these exhaust the tensor product. For $k=0$ only the first summand occurs. Iteration gives Eq.~\eqref{b:schur}. For even $n$, the eigenspace of the collective $z$ spin with eigenvalue $j$ has dimension $\binom n{N-j}=\sum_{h=j}^N\dim\spc M_h$, since every spin $h\ge j$ contributes one weight-$j$ ket per copy. Subtracting the corresponding count at weight $j+1$ gives the multiplicity in Sec.~\ref{b:spin-subsection}.

To check Eq.~\eqref{b:split} for arbitrary data, the inclusion of fully symmetric tensors into tensors symmetric within the specified groups preserves inner products. It commutes with $U$ acting on every factor. To obtain Eq.~\eqref{e:dicke-split}, fix excitation counts $m_a$ summing to $m$. Of the $\binom{2j}{m}$ computational basis strings in $\ket{2j,m}$, precisely $\prod_a\binom{2j_a}{m_a}$ have those counts in the specified groups. Summing those strings yields the normalized product Dicke ket with the coefficient displayed in Eq.~\eqref{e:dicke-split}. In particular $\Gamma_j$ splits each coherent power as stated. The two averages in Eq.~\eqref{b:resolution} commute with every gate $D_j(U)$ on the irrep register $\spc{R}_j$. Schur's lemma makes each a scalar multiple of the identity, and its trace fixes that scalar. The qubit latitude coordinate satisfies $p=(1-\cos\theta)/2$ for polar angle $\theta$, giving the uniform ray measure used in Eq.~\eqref{b:dicke-state}.
\end{proof}

\subsection{Proof of Lemma~\ref{lem:dicke}. Dicke-basis alignment}\label{e:dicke}
\begin{proof}
We compare the two encoded coherent vectors by separating their binomial amplitude profiles from their azimuthal phases. For fixed $k$, the band $h$ and offset $\nu$ in Eq.~\eqref{b:dicke-map} recover $m=\nu+a_k(h)$. Thus distinct Dicke kets have distinct images, and $J_k$ preserves inner products. The labels satisfy $0\le h<B$ and $-k\le m-a_k(h)\le k$.

\medskip
\noindent\textit{Probability of crossing a band boundary.}
We first bound the error from centering a coherent vector in the band of its latitude $p$. For $h=h(p)$ define the auxiliary ket at the same $p,\phi$ by
\[
 \ket{u_{k,h}}=\sum_{m=0}^{k} e^{im\phi}\sqrt{P_{k,p}(m)}
          \ket h_{\rm band}\ket{m-a_k(h)}_{\rm offset}.
\]
Here every term carries the same band label $h$. Terms with $h(m/k)=h$ agree with the physical encoding. The remaining parts of the two vectors occupy orthogonal bands and have equal squared norm. Consequently, for $M\sim P_{k,p}$,
\begin{equation}
 \big\|J_k\ket{p,\phi;k}-\ket{u_{k,h}}\big\|^2
     =2\Pr\{h(M/k)\ne h(p)\}.
 \label{e:band}
\end{equation}
Crossing an internal boundary $y=r/B$, $r=1,\ldots,B-1$, implies $|M/k-p|\ge |p-y|$. The probability of crossing that boundary is bounded by $\min(1,[4k(p-y)^2]^{-1})$ by Chebyshev's inequality and $\operatorname{Var}(M/k)=p(1-p)/k$. Its integral over $p$ is at most $2/\sqrt{k}$, by extending the integral to the real line and splitting at $|p-y|=1/(2\sqrt{k})$. Summing over the $B-1$ internal boundaries bounds the mean in Eq.~\eqref{e:band} by $4(B-1)/\sqrt{k}$. The same estimate applies to the reference count $k_0$.

\medskip
\noindent\textit{Comparison inside the common band.}
To bound the distance between the auxiliary vectors, write their centered index as $\nu=m-a_k(h)$. The amplitude at $\nu$ has phase $e^{i\nu\phi}e^{ia_k(h)\phi}$, so multiplying $\ket{u_{k_0,h}}$ by $e^{i(a_k(h)-a_{k_0}(h))\phi}$ aligns all its phases with $\ket{u_{k,h}}$. For either wire count $k'\in\{k,k_0\}$, write $\mu_{k'}(\nu)=P_{k',p}(\nu+a_{k'}(h))$, extending the binomial mass by zero outside its support. The squared distance after phase alignment satisfies
\[
 \sum_{\nu\in\mathbb Z}\big(\sqrt{\mu_k(\nu)}-\sqrt{\mu_{k_0}(\nu)}\big)^2
 \le\sum_{\nu\in\mathbb Z}|\mu_k(\nu)-\mu_{k_0}(\nu)|=2\|\mu_k-\mu_{k_0}\|_{\rm TV}.
\]

Put $q=\min(k,k_0)$, $l=|k-k_0|$ and $\delta_h=a_{q+l}(h)-a_q(h)$. The longer binomial has the distribution of $M+M'$ for independent $M\sim P_{q,p}$ and $M'\sim P_{l,p}$. After a common translation, the two centered laws are those of $M$ and $M+M'-\delta_h$. For an integer unimodal distribution, summing the increases and decreases of its masses gives total variation distance from its unit translate equal to its peak mass. Thus translating by any integer $v$ costs at most $|v|\max_mP_{q,p}(m)$ for the binomial, which is unimodal by the ratio of successive masses. Fourier inversion gives, for $0<p<1$,
\begin{equation}
 \max_mP_{q,p}(m)\le\frac{1}{2\pi}\int_{-\pi}^{\pi}
 |1-p+pe^{i\theta}|^q\,d\theta\le
 \frac{c}{\sqrt{qp(1-p)}}.
 \label{e:peak}
\end{equation}
For the second bound, the squared modulus is $1-4p(1-p)\sin^2(\theta/2)$. Use $1-y\le e^{-y}$, $|\sin(\theta/2)|\ge|\theta|/\pi$ and integrate the resulting Gaussian. Averaging the translation bound over $M'$ and using convexity of total variation yields
\begin{align}
 \|\mathcal L(M+M'-\delta_h)-\mathcal L(M)\|_{\rm TV}
 &\le \frac{c\mathbb E|M'-\delta_h|}{\sqrt{qp(1-p)}}\nonumber\\
 &\le c\sqrt{l/q}+\frac{c(l/B+1)}{\sqrt{qp(1-p)}} .
 \label{e:binomial}
\end{align}
Indeed $\mathbb E|M'-lp|\le\sqrt{lp(1-p)}$ and $|lp-\delta_h|\le l|p-p_h|+1\le l/B+1$, including both roundings. The integral of $[p(1-p)]^{-1/2}$ over $[0,1]$ equals $\pi$.

Combining the two band errors in Eq.~\eqref{e:band} and the aligned in-band error in Eq.~\eqref{e:binomial} uses $\|\sum_{r=1}^3 x_r\|^2\le3\sum_{r=1}^3\|x_r\|^2$. Since $q\ge k_0/2$, the integrated squared distance is at most $c(B+\sqrt l+l/B+1)/\sqrt{k_0}$. Substituting $B=\lceil\sqrt\Delta\rceil$ and $l\le\Delta$ gives Eq.~\eqref{b:alignment}.
\end{proof}

\subsection{Proof of Lemma~\ref{lem:encode}. The common data register}\label{e:encode}
\begin{proof}
We first bound leakage outside $\spc{S}_{r(j)}$. By Eqs.~\eqref{b:split} and~\eqref{b:W} the coherent inputs in the spin-$j$ and reference spin-$r(j)$ placements factor across the slots. Their coarse factors coincide and have unit overlap. For a unit qubit $\ket v$ the absolute overlap in slot $i$ is
\[
 f_i(v)=\left|
   \big(J_{i,2j_i(0)}\ket v^{\otimes2j_i(0)}\big)^\dagger
   \big(J_{i,2j_i}\ket v^{\otimes2j_i}\big)\right|.
\]
The reference ket $W_{r(j)}\ket v^{\otimes2r(j)}$ is a unit vector in $\spc S_{r(j)}$ by Eq.~\eqref{b:carrier}. 
Consider its absolute overlap with $W_j\ket v^{\otimes2j}$.
The two placements have the same coarse-block state, so their absolute overlap is the product of the fine-slot overlaps  $\prod_{i=0}^{d_{\rm tot}-1}f_i(v)$ by Eq.~\eqref{b:split}. Projecting onto $\spc S_{r(j)}$ therefore gives
\begin{equation}
 \big\|(\Id-P_{r(j)})W_j\ket v^{\otimes 2j}\big\|^2
 \le1-\prod_i f_i(v)^2\le\sum_i(1-f_i(v)^2)\le\sum_i2(1-f_i(v)).
 \label{e:product}
\end{equation}
The last expression is the sum of squared slot distances minimized over their individual phases. In an active slot put $k=2j_i$ and $k_0=2j_i(0)$ in Eq.~\eqref{b:alignment}. The largest change $\Delta$ in the wire count satisfies $\Delta/k_0\le 3/A\le1/2$, and $k_0\ge2A$. Thus the mean squared slot distance is at most $c\sqrt{(\Delta+1)/k_0}\le c' A^{-1/2}$. The coarse block and all inactive fine slots contribute zero. Averaging the left side using Eq.~\eqref{b:resolution} gives
\begin{equation}
 \int\big\|(\Id-P_{r(j)})W_j\ket v^{\otimes2j}\big\|^2\,dv
 =\frac{1}{2j+1}\Tr\big[W_j^\dagger(\Id-P_{r(j)})W_j\big]\le c d_{\mathrm{tot}} A^{-1/2}.
 \label{e:leakage}
\end{equation}
This is a normalized trace bound on the entire spin-$j$ space. In Sec.~\ref{d:random}, we use the common list of gates to obtain a uniform channel bound for arbitrary inputs, including those entangled with a reference register.
To obtain the polar isometry in Eq.~\eqref{b:polar}, send each vector $\sqrt{W_j^\dagger P_{r(j)}W_j}\ket\psi$ to $P_{r(j)}W_j\ket\psi$. This prescription preserves inner products and thus defines an isometry on the range of the square root. Extend it to $F_j:\spc R_j\to\spc S_{r(j)}$ by completing orthonormal bases, which is possible since $2j+1\le n+1$. Then $F_j^\dagger W_j=F_j^\dagger P_{r(j)}W_j=\sqrt{W_j^\dagger P_{r(j)}W_j}$. Expanding $E_j$ and using $\sqrt{x}\ge x$ on the spectrum of $W_j^\dagger P_{r(j)}W_j$ in $[0,1]$ gives
\begin{equation}
 \Tr E_j=2\Tr\!\left[\Id-\sqrt{W_j^\dagger P_{r(j)}W_j}\right]
 \le 2\Tr\big[W_j^\dagger(\Id-P_{r(j)})W_j\big].
 \label{e:polar}
\end{equation}
The trace bound follows from Eq.~\eqref{e:leakage}, and $\|F_j-W_j\|_{\rm op}\le2$ gives the operator bound in Eq.~\eqref{b:encoding-error}. Alice uses this fixed linear isometry coherently on each sector.
\end{proof}

\subsection{Proof of Lemma~\ref{lem:load}. Circuit on fixed query wires}\label{e:load}
\begin{proof}
For each $m=0,\ldots,2\ell$, prescribe the basis map
\[
 \big(J_{i,2\ell}\ket{2\ell,m}\big)\ket0_{Q_i}
 \ \longmapsto\ \ket0_{\spc H_i}\ket{2\ell,m}\ket\omega^{\otimes(N_i-\ell)} .
\]
Both lists are orthonormal in $\spc H_i\otimes(\mathbb C^2)^{\otimes2N_i}$. Completing them to orthonormal bases extends this map to a unitary $L_{i,\ell}$. By linearity it transfers the Dicke amplitudes of any embedded $\ket\psi$ to the first $2\ell$ query wires, proving Eq.~\eqref{b:loader}. Those wires undergo $D_\ell(U)$, and $(U\otimes U)\ket\omega=\det(U)\ket\omega=\ket\omega$ leaves every singlet fixed. The inverse basis map restores the wires to zero and places $J_{i,2\ell}D_\ell(U)\ket\psi$ in the data register, as in Eq.~\eqref{b:load-action}. Tensoring the identity on a reference register preserves both equations. The same spin label coherently selects the loader and its inverse.
\end{proof}

\subsection{Proof of Lemma~\ref{lem:sample}. Matrix sampling}\label{e:sample}
\begin{proof}
The trace of the $2p$-th power of a Hermitian matrix bounds its operator norm to power $2p$. Expand $\mathbb E\Tr(\sum_aY_a)^{2p}$ into ordered products of $2p$ matrices. If index $a$ occurs once, the surrounding products $H,K$ depend only on the other matrices. Independence gives $\mathbb E[HY_aK\mid(Y_b)_{b\ne a}]=H(\mathbb EY_a)K=0$. A surviving word has at most $p$ distinct indices, and its expected trace has absolute value at most $(\dim\spc H)M^{2p}$. For $L\ge p$ the number of such words is bounded by
\begin{equation}
 \sum_{k=1}^{p}\binom Lk k^{2p}
 \le (p+1)\frac{L^p}{p!}p^{2p}\le (2e Lp)^p .
 \label{e:words}
\end{equation}
Indeed, $L^k/k!$ increases up to $k=p$, $p!\ge(p/e)^p$, and $p+1\le2^p$. Divide the trace bound by $L^{2p}$ and apply Markov's inequality at $\delta^{2p}$ to obtain Eq.~\eqref{a:sample}.
\end{proof}

\end{document}